\documentclass[aps,reprint,superscriptaddress,preprintnumbers,nofootinbib,nolongbibliography]{revtex4-2}

\usepackage{amsmath,amssymb,bm,mathtools}
\usepackage{graphicx}
\usepackage{xcolor}
\usepackage{microtype}
\usepackage[hidelinks]{hyperref}

\newcommand{\xb}{\bar x}
\newcommand{\dd}{\mathrm d}
\newcommand{\order}{\mathcal O}
\newcommand{\prlheading}[1]{\par\medskip\noindent\textit{#1.---}}

\makeatletter
\AtBeginDocument{\let\bibinfo@X@title\@gobble}
\makeatother

\begin{document}

\preprint{USTC-ICTS/PCFT-26-111}

\title{Three-loop QCD predictions for the photon-to-pion transition form factor and deeply virtual Compton scattering}

\author{Feng Feng}
\email{f.feng@outlook.com}
\affiliation{China University of Mining and Technology,
Beijing 100083, China\vspace{0.03cm}}
\affiliation{Institute of High Energy Physics, Chinese Academy of Sciences,
Beijing 100049, China\vspace{0.03cm}}

\author{Yu Jia}
\email{yjia@m.scnu.edu.cn}
\affiliation{State Key Laboratory of Nuclear Physics and Technology,
Institute of Quantum Matter, South China Normal University,
Guangzhou 510006, China\vspace{0.03cm}}
\affiliation{Guangdong Basic Research Center of Excellence for Structure and
Fundamental Interactions of Matter, Guangdong Provincial Key Laboratory of
Nuclear Science, Guangzhou 510006, China\vspace{0.03cm}}

\author{Yuanche Liu}
\email{liuyuanche@mail.ustc.edu.cn}
\affiliation{Interdisciplinary Center for Theoretical Study,
University of Science and Technology of China, Hefei, Anhui 230026, China\vspace{0.03cm}}

\author{Guang Tang}
\email{tangg@ihep.ac.cn}
\affiliation{Institute of High Energy Physics, Chinese Academy of Sciences,
Beijing 100049, China\vspace{0.03cm}}
\affiliation{School of Physical Sciences, University of Chinese Academy of
Sciences, Beijing 100049, China\vspace{0.03cm}}

\author{Yu Wu}
\email{wy626@mail.ustc.edu.cn}
\affiliation{Laboratoire d'Annecy de Physique Th\'eorique (LAPTh),
Universit\'e Savoie Mont Blanc, CNRS,
9 Chemin de Bellevue, F-74940 Annecy, France\vspace{0.03cm}}
\affiliation{Interdisciplinary Center for Theoretical Study,
University of Science and Technology of China, Hefei, Anhui 230026, China\vspace{0.03cm}}

\author{Yang Zhang}
\email{yzhphy@ustc.edu.cn}
\affiliation{Interdisciplinary Center for Theoretical Study,
University of Science and Technology of China, Hefei, Anhui 230026, China\vspace{0.03cm}}
\affiliation{Peng Huanwu Center for Fundamental Theory,
Hefei, Anhui 230026, China\vspace{0.03cm}}
\affiliation{Center for High Energy Physics, Peking University,
Beijing 100871, China\vspace{0.03cm}}

\date{\today}

\begin{abstract}
We present the first next-to-next-to-next-to-leading-order QCD calculation of the $\gamma\gamma^*\to\pi^0$ transition form factor at leading twist. Employing the Kr\"ankl--Manashov scheme for a consistent treatment of $\gamma_5$ in dimensional regularization, we derive the infrared-finite three-loop hard-scattering kernel in fully analytic form and convert it to the $\overline{\mathrm{MS}}$ scheme. Convolving this kernel with the pion distribution amplitude from recent lattice QCD, we find that the three-loop correction brings the prediction closer to experiment. Upon analytic continuation, the same kernel governs the nonsinglet axial channel of deeply virtual Compton scattering, where we compare our state-of-the-art prediction with JLab Hall~A measurements.
\end{abstract}

\maketitle

\prlheading{\color{blue} Introduction}
The $\gamma\gamma^*\to\pi^0$ transition form factor (TFF) constitutes a classical hard exclusive observable in QCD, providing a clean probe of the internal structure of the pion. It also enters directly the hadronic light-by-light (HLbL) contribution to the muon anomalous magnetic moment, $a_\mu=(g-2)_\mu/2$, through the dispersive pion-pole term~\cite{Aoyama:2020ynm,Aliberti:2025WP25,Hoferichter:2018dispersive}. A precise determination of the $\pi^0$ TFF is therefore indispensable for pinning down this contribution.

At low $Q^2$, the pion TFF is dictated by the Adler-Bell-Jackiw chiral anomaly~\cite{Adler:1969gk,Bell:1969ts} and can be adequately described within chiral perturbation theory~\cite{Bijnens:1989ff,Ametller:1991jv}. Complementary first-principles predictions of the $Q^2$ dependence have also been inferred from lattice QCD~\cite{Feng:2012ck,Gerardin:2019vio,Alexandrou:2023PionTFF,Gerardin:2025PseudoscalarTFF,Lin:2025PionPole}. At high $Q^2$, asymptotic freedom permits a rigorous treatment within collinear factorization~\cite{Lepage:1979zb,Lepage:1980fj,LepageBrodsky1979PRL,EfremovRadyushkin1980TMP,EfremovRadyushkin1980,DuncanMueller1980PLB,DuncanMueller1980PRD} (for a classical review, see Ref.~\cite{ChernyakZhitnitsky1984}), establishing this process as an ideal testing ground for perturbative QCD (pQCD) in hard exclusive reactions.

Over the past few decades, the $\gamma\gamma^*\to\pi^0$ TFF has been measured over a wide range of momentum transfer by the {\tt CELLO}~\cite{CELLO:1991TFF}, {\tt CLEO}~\cite{CLEO:1998TFF}, {\tt BaBar}~\cite{BaBar:2009mc}, {\tt Belle}~\cite{Belle:2012wwz}, and {\tt BESIII}~\cite{BESIII:2025PionTFF} collaborations. In the high-$Q^2$ regime, the {\tt BaBar} and {\tt Belle} measurements extend up to $Q^2=40~\mathrm{GeV}^2$, enabling direct tests of pQCD predictions for the scaled form factor $Q^2 F_{\gamma\pi}(Q^2)$ and motivating theoretical calculations at higher perturbative accuracy.

Within collinear factorization, the photon-to-pion TFF factorizes into the convolution of a perturbatively calculable hard-scattering coefficient function with the leading-twist pion light-cone distribution amplitude (DA). The leading order (LO) 
prediction for the $\gamma\gamma^*\to\pi^0$ TFF was established in the late 1970s, 
pioneering the application of pQCD to hard exclusive processes~\cite{Lepage:1979zb,Lepage:1980fj}. 
The next-to-leading-order (NLO) QCD corrections followed 
a few years later~\cite{delAguila:1981nk,Braaten:1982yp,Kadantseva:1985kb}~\footnote{The photon-to-pion TFF has also been investigated within other theoretical approaches, including light-cone sum rules~\cite{Khodjamirian:1997tk,Wang:2017PionPhoton,Shen:2019PhotonHigherTwist} and the $k_T$-factorization framework~\cite{Musatov:1997pu,Nandi:2007KT,Li:2009PionKT,Li:2014JointResummation,Chai:2025MesonFormFactors}.}. 
Following the partial next-to-next-to-leading-order (NNLO) results obtained by Meli\'c {\it et al.}~\cite{Melic:2002ij} 
within the conformal operator product expansion (OPE), 
the complete NNLO QCD corrections to the photon-to-pion TFF were derived analytically by two independent 
groups~\cite{Braun:2021grd,Gao:2021iqq}, and recently extended to the 
doubly virtual case~\cite{Shi:2026DoubleVirtual,Chen:2026DoubleVirtual}.

An intimately related observable is deeply virtual Compton scattering (DVCS), $\gamma^* N\to\gamma N$, particularly in the nonsinglet axial channel. This process offers a golden channel for extracting the generalized parton distributions (GPDs) of the nucleon~\cite{Mueller:1998fv,Ji:1996ek,Ji:1996nm,Radyushkin:1996nd,Radyushkin:1997ki} (for comprehensive reviews, see Refs.~\cite{Diehl:2003ny,Belitsky:2005qn,Guo:2026GPDReview}). Unifying ordinary parton distribution functions and elastic form factors, GPDs encode the transverse spatial and longitudinal momentum tomography of quarks and gluons, as well as fundamental properties such as parton orbital angular momentum and the nucleon's mechanical structure, and play a pivotal role in unraveling the three-dimensional internal structure of the nucleon. Remarkably, the hard-scattering kernels of the two processes are related by crossing symmetry~\cite{Belitsky:1997rh,Belitsky:1999rd}.

Over the past two decades, DVCS has been extensively measured by the {\tt H1}~\cite{H1:2001nez}, {\tt ZEUS}~\cite{ZEUS:2003pdi}, {\tt HERMES}~\cite{HERMES:2001bob}, {\tt COMPASS}~\cite{COMPASS:2018pup}, and Jefferson Lab {\tt Hall~A}~\cite{MunozCamacho:2006hx,Benali:2020HallA,Georges:2022icq} and {\tt CLAS}~\cite{CLAS:2001wjj,Christiaens:2022jvv} experiments (see Ref.~\cite{dHose:2016mda} for a comprehensive overview), and remains a flagship program of the {\tt JLab 22~GeV} upgrade and the forthcoming Electron-Ion Collider ({\tt EIC/EicC})~\cite{AbdulKhalek:2021gbh,Anderle:2021wcy}. Advancing the perturbative precision of the DVCS hard coefficient functions is therefore essential for reliably extracting GPDs from increasingly precise measurements.
On the theoretical side, the various DVCS coefficient functions have been computed through NLO~\cite{Ji:1997nk,Ji:1998xh,Belitsky:1997rh,Mankiewicz:1997bk,Belitsky:1999rd} and NNLO~\cite{Braun:2020yib,Braun:2021grd,Braun:2022bpn,Ji:2023xzk}, and have been extended to three loops in the nonsinglet vector channel very recently~\cite{Chen:2026N3LODVCS}.

In this paper, we bridge this gap by presenting the first analytic derivation of the three-loop hard-scattering kernel for the photon-to-pion TFF, advancing the theoretical precision from NNLO to next-to-next-to-next-to-leading order (N$^3$LO). We confront our predictions with available data using recent lattice QCD pion DAs. Exploiting analytic continuation to the nonsinglet axial channel of DVCS, we further evaluate N$^3$LO corrections to the isovector Compton form factors and examine their impact on the flavor-separated amplitudes extracted by Jefferson Lab {\tt Hall~A}~\cite{Benali:2020HallA}.

\prlheading{\color{blue} Collinear factorization at leading twist}
We consider the process $\gamma^*(q)\gamma(k)\to\pi^0(p)$ with kinematics $p=q+k$, $q^2=-Q^2<0$, and $k^2=p^2=0$. In the isospin limit, the neutral pion state is given by $\pi^0=(u\bar u-d\bar d)/\sqrt2$. The photon-to-pion TFF is defined by 
\begin{align}
 &\langle\pi^0(p)|j_{\mu}^{\rm em}(0)|\gamma(k,\lambda)\rangle
 \nonumber\\
 &\quad=e^2\epsilon_{\mu\nu\alpha\beta}\,
 \varepsilon^\nu(k,\lambda)\,q^\alpha k^\beta F_{\gamma\pi}(Q^2),
 \label{eq:tff-definition}
\end{align}
where $\varepsilon^\nu(k,\lambda)$ denotes the polarization vector of the incident photon. The electromagnetic current is given by $j_\mu^{\rm em}= e\sum_q e_q \bar q\gamma_\mu q$, with $e_q$ representing the quark charge in units of the positron charge $e$.

For $Q^2\gg\Lambda_{\rm QCD}^2$, leading-twist collinear factorization yields~\cite{Lepage:1980fj}
\begin{align}
 F_{\gamma\pi}(Q^2)
 &=\frac{f_\pi}{\sqrt2}(e_u^2-e_d^2)
 \int_0^1\!\dd x\,\phi_\pi(x,\mu_F)
 \nonumber\\
 &\quad\times\mathcal T_H(x,Q^2;\mu_R,\mu_F),
 \label{eq:factorization}
\end{align}
with $e_u=2/3$ and $e_d=-1/3$. Here, $\phi_\pi$ denotes the leading-twist pion DA, $\mathcal T_H$ represents the hard-scattering kernel, and $\mu_R$ ($\mu_F$) indicates the renormalization (factorization) scale.

The scale dependence of the pion DA is governed by the Efremov--Radyushkin--Brodsky--Lepage (ERBL) evolution equation~\cite{EfremovRadyushkin1980,EfremovRadyushkin1980TMP,Lepage:1979zb,Lepage:1980fj},
\begin{equation}
 \mu_F\frac{\dd}{\dd\mu_F}\phi_\pi(x,\mu_F)
 =\int_0^1\!\dd y\,V(x,y;\alpha_s(\mu_F))\,\phi_\pi(y,\mu_F),
\label{eq:da-evolution}
\end{equation}
where $V$ denotes the ERBL kernel.

\begin{figure}
\centering
\includegraphics[width=0.45\textwidth]{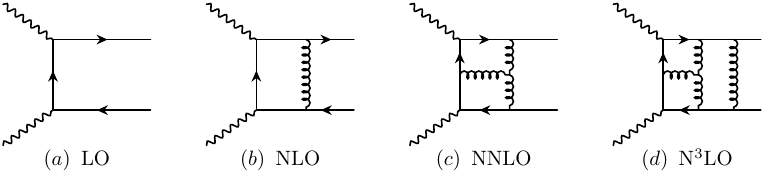}
\caption{Representative Feynman diagrams contributing to the $\gamma^*\gamma\to \pi^0$ TFF
through N$^3$LO in $\alpha_s$.}
\label{Single:virtual:pion:FF:Diagrams}
\end{figure}

We expand the hard-scattering kernel in powers of $\alpha_s$ as
\begin{equation}
 \mathcal T_H=\frac{1}{Q^2}\left[
 \sum_{k=0}^{3}\left(\frac{\alpha_s(\mu_R)}{\pi}\right)^k
 T_H^{(k)}+\mathcal O(\alpha_s^4)\right].
 \label{eq:hard-expansion}
\end{equation}

The tree-level coefficient function reads
\begin{equation}
 T_H^{(0)}=\frac{1}{x\xb},
 \label{eq:tree-kernel}
\end{equation}
where $\xb=1-x$. Charge conjugation invariance implies $\mathcal T_H(x)=\mathcal T_H(\xb)$.

\prlheading{\color{blue} Outline of perturbative matching}
To extract $\mathcal T_H$, we replace the pion in Eq.~\eqref{eq:tff-definition} by a massless, collinear, color-singlet, isovector $q(xp)\bar q(\xb p)$ pair. For a consistent and systematic treatment of $\gamma_5$ in dimensional regularization, we employ the Kr\"ankl--Manashov (KM) scheme~\cite{KraenklManashov2011} throughout.
Keeping all spinor indices open in $d=4-2\epsilon$ dimensions and stripping the external spinors, photon polarization vector, and charge factor $e^2(e_u^2-e_d^2)/\sqrt2$ from the partonic amplitude, the resulting tensor $\mathcal T^{\mu\nu}$ factorizes as~\cite{Chen:2026DoubleVirtual} 
\begin{equation}
 \bigl[\mathcal T^{\mu\nu}\bigr]^\alpha{}_\beta
 =\bigl[(\mathcal T_H)^{\mu\nu}\bigr]^\rho{}_\sigma
 \otimes\Phi^{\alpha\sigma}{}_{\rho\beta},
 \label{eq:km-hadronic-matching}
\end{equation}
where $\Phi$ denotes the partonic DA defined in Eq.~\eqref{app:eq:km-lcda-definition}, $\otimes$ 
represents the momentum-fraction convolution over $[0,1]$, and the spinor indices $\alpha,\beta$ ($\rho,\sigma$) 
are associated with the external quark (light-ray operator).

Since all loop corrections to the bare on-shell DA are scaleless, $\Phi=\mathcal Z_{\rm KM}$, where $\mathcal Z_{\rm KM}$ denotes the renormalization factor of the partonic DA in the KM scheme (see Appendix~\ref{app:km-z}).
Suppressing spinor indices for brevity, we obtain $(\mathcal T_H^{(0)})^{\mu\nu}=(\mathcal T^{(0)})^{\mu\nu}$ and, for $k=1,2,3$,
\begin{equation}
 (\mathcal T_H^{(k)})^{\mu\nu}
 =(\mathcal T^{(k)})^{\mu\nu}
 -\sum_{j=1}^{k}(\mathcal T_H^{(k-j)})^{\mu\nu}
 \otimes\mathcal Z_{\rm KM}^{(j)}.
 \label{eq:matching-orders}
\end{equation}

After the cancellation of IR poles in the matching procedure, projection onto the Dirac structure $\frac{1}{4}\bigl[(\mathcal T_H)^{\mu\nu}\bigr]^\rho{}_\sigma(\!\not\!p\gamma_5)^\sigma{}_\rho=i\epsilon^{\mu\nu\eta\lambda}q_\eta k_\lambda\,\mathcal T_H$ in four dimensions yields $\mathcal T_{H,\mathrm{KM}}$, and hence the coefficients $T_{H,\mathrm{KM}}^{(k)}$ in Eq.~\eqref{eq:hard-expansion}.

Since the pion DA is conventionally defined in the $\overline{\mathrm{MS}}$ scheme, it is advantageous to convert the hard-scattering kernel from the KM to the $\overline{\mathrm{MS}}$ scheme.
This conversion, implemented via $\Phi_{\pi,\mathrm{KM}}=\mathcal R\otimes\Phi_{\pi,\overline{\mathrm{MS}}}$ (Appendix~\ref{app:km-conversion}), yields for $k=1,2,3$
\begin{equation}
 T_{H,\overline{\mathrm{MS}}}^{(k)}-T_{H,\mathrm{KM}}^{(k)}
 =\sum_{j=1}^{k} T_{H,\mathrm{KM}}^{(k-j)}\otimes R^{(j)},
 \label{eq:conversion}
\end{equation}
where $R^{(j)}$ denotes the $\mathcal O((\alpha_s/\pi)^j)$ coefficient of $\mathcal R$.
Details through NNLO are presented in Appendices of Ref.~\cite{Chen:2026DoubleVirtual}.

\prlheading{\color{blue} Description of the calculation}
We employ \texttt{QGRAF}~\cite{Nogueira:1993QGRAF} to generate the Feynman diagrams and amplitudes for 
$\gamma^*(q)\gamma(k)\to q(xp)\bar q(\xb p)$ (see Fig.~\ref{Single:virtual:pion:FF:Diagrams}), yielding approximately 3000 diagrams at N$^3$LO.
The amplitudes are constructed in Feynman gauge with open spinor indices in $d=4-2\epsilon$ dimensions using \texttt{HepLib}~\cite{Feng:2021kha}, partial-fractioned via \texttt{Apart}~\cite{Feng:2012iq}, and reduced through integration-by-parts (IBP) identities~\cite{Chetyrkin:1981qh,Tkachov:1981wb} to approximately 1800 three-loop master integrals, which are subsequently evaluated using the differential equation method~\cite{Kotikov:1990kg,Remiddi:1997ny,Gehrmann:1999as}.

The one-loop integrals reduce to massless bubbles. For the analytic evaluation of the two- and three-loop master integrals we treat 11 and 18 families, respectively. Our IBP reductions use \texttt{Kira}~\cite{Lange:2025Kira3} with \texttt{FireFly}~\cite{Klappert:2019emp} for finite-field reconstruction. Guided by leading singularities, we construct linear combinations of uniform transcendental weight. After factoring out the overall scale, we choose a canonical basis~\cite{Henn:2013pwa} satisfying
\begin{equation}
 \dd\vec f=\epsilon\bigl(A_0\,\dd\ln x+A_1\,\dd\ln\xb\bigr)\vec f,
\end{equation}
where $A_0$ and $A_1$ are constant matrices. Iterating in $\epsilon$ yields Goncharov polylogarithms~\cite{Goncharov:2001iea,Duhr:2019PolyLogTools} of weight up to six.

We reconstruct boundary constants from high-precision \texttt{AMFlow}~\cite{Liu:2022chg} values at $x=1/2$ using integer relations at each weight. We relate equivalent integrals across families and check the resulting solutions against the original differential equations and closed-form results for a subset of integrals. For the three-loop amplitude, we combine the reduction coefficients with the inverse basis transformation before expanding in $\epsilon$. This step cancels spurious poles that would otherwise require higher-weight integrals. Substituting the scalar integrals into the coefficients of the Dirac structures gives $(\mathcal T^{(k)})^{\mu\nu}$ for $k=1,2,3$ with open spinor indices.

For the perturbative computation of the DA of a free, massless, color-singlet, iso-nonsinglet $q\bar{q}$ pair, we employ \texttt{QGRAF}~\cite{Nogueira:1993QGRAF} and \texttt{HepLib}~\cite{Feng:2021kha} to generate the Feynman diagrams and the corresponding amplitudes, yielding approximately 2000 three-loop diagrams.
The two-loop results are inherited from the recent calculation~\cite{Chen:2026DoubleVirtual}, in which off-shell external quarks were used to regularize the IR singularities and the amplitudes were evaluated with \texttt{AmpRed}~\cite{Chen:2025AmpRed,Chen:2025AmpRedContinuation}.
At the three-loop order, we retain on-shell external quarks and employ the large language model to isolate the UV poles in analytic form within the KM scheme, demonstrating its formidable power.

The renormalization factors $\mathcal Z_{\rm KM}^{(k)}$ ($k=1,2,3$) are extracted from the light-ray operator matrix element defined in Eq.~\eqref{app:eq:km-lcda-definition}.
The convolutions in Eq.~\eqref{eq:matching-orders}, arising in the collinear subtraction, necessitate the computation of the one- and two-loop hard functions through $\order(\epsilon^2)$ and $\order(\epsilon)$, respectively.

\prlheading{\color{blue} Higher-order corrections to the hard-scattering kernel}
Setting $\mu_F=\mu_R\equiv\mu$ and $L_Q=\ln(\mu^2/Q^2)$, we obtain the NLO hard-scattering kernel in the $\overline{\mathrm{MS}}$ scheme:
\begin{align}
 &T^{(1)}_{H,\overline{\mathrm{MS}}}(x)
 =T^{(1)}_{H,\mathrm{KM}}(x)
 -\frac{3C_F}{4}\left[\frac{\ln x}{\xb}+\frac{\ln\xb}{x}\right]
 \nonumber\\
 &\quad=\frac{C_F}{4}\Biggl\{\frac{1}{x}\Bigl[-9+\ln^2x-\ln\xb
 \nonumber\\
 &\qquad\quad -(3+2\ln x)L_Q\Bigr]+(x\to1-x)\Biggr\},
 \label{eq:nlo-msbar-single}
\end{align}
which reproduces the established results~\cite{delAguila:1981nk,Braaten:1982yp,Kadantseva:1985kb}. Our NNLO kernel is in full agreement with Refs.~\cite{Braun:2021grd,Gao:2021iqq} and the singly virtual limit of Refs.~\cite{Shi:2026DoubleVirtual,Chen:2026DoubleVirtual}. At N$^3$LO, the complete cancellation of IR poles after collinear subtraction provides a nontrivial validation of leading-twist factorization. The $L_Q$-dependent terms in the KM-$\overline{\mathrm{MS}}$ difference satisfy the conversion relation of Eq.~\eqref{eq:conversion}, and the scale dependence is verified against renormalization-group invariance using the ERBL kernels through three loops~\cite{DittesRadyushkin1984,Sarmadi1984,MikhailovRadyushkin1985,Mueller:1993hg,Mueller:1994cn,Braun:2017cih,Chen:2026ThreeLoopEvolution}.

A powerful consistency check on the hard-scattering kernel emerges in the endpoint limit $x\to 0$. All apparent $1/x^3$ and $1/x^2$ singularities cancel, and in the kinematic regime $Q^2\gg xQ^2\gg\Lambda_{\rm QCD}^2$, the leading $1/x$ behavior---identical in both schemes---factorizes as~\cite{Schoenleber:2022Threshold,Schoenleber:2024dvq}
\begin{equation}
 \mathcal T_H(x,Q^2;\mu)
 \xrightarrow{x\to 0}
 \frac{1}{xQ^2}\,H(Q^2,\mu)\,J_\gamma(xQ^2,\mu),
 \label{eq:endpoint-factorization}
\end{equation}
where the hard function $H$ is the spacelike quark form factor~\cite{Baikov:2009bg,Lee:2010cga,Gehrmann:2010ue} and $J_\gamma$ is the radiative jet function~\cite{Lunghi:2002ju,Bosch:2003fc,Liu:2020ydl,Liu:2026ajj,Huang:2026fck}. Remarkably, Eq.~\eqref{eq:endpoint-factorization} reproduces all 22 nonvanishing $L_Q^i\ln^j x$ terms in $T_H^{(3)}$, encompassing the leading logarithms of Ref.~\cite{Schoenleber:2022Threshold} and the nonlocal $16\zeta_3/81$ contribution to $\ln^3 x$~\cite{Liu:2020ydl}. The analytic hard-scattering kernels in both the KM and MS schemes through three loops, together with the endpoint expansion at $\mu=Q$~\eqref{eq:endpoint-at-Q}, are compiled in Appendix~\ref{app:kernel}.

\begin{samepage}
\prlheading{\color{blue} N$^3$LO predictions in Gegenbauer expansion}
The leading-twist pion DA is expanded in Gegenbauer polynomials as
\begin{subequations}\label{eq:pheno-gegenbauer}
\begin{align}
 \phi_\pi(x,\mu)&=\sum_{n=0,2,\ldots}a_n(\mu)\,\psi_n(x),\\
 \psi_n(x)&=6x\xb\,C_n^{(3/2)}(2x-1),
\end{align}
\end{subequations}
\end{samepage}
with $a_0=1$ and vanishing odd moments enforced by $C$-invariance.
Substituting Eq.~\eqref{eq:pheno-gegenbauer} into the factorization formula~\eqref{eq:factorization} yields
\begin{align}
 Q^2 F_{\gamma\pi}(Q^2)
 &=\frac{\sqrt2 f_\pi}{6}\sum_{n=0,2,\ldots}a_n(\mu)
 \nonumber\\
 &\quad\times\sum_{k=0}^{3}
 \left(\frac{\alpha_s(\mu)}{\pi}\right)^k c_n^{(k)},
 \label{eq:pheno-master}\\
 c_n^{(k)}
 &=\int_0^1\!\dd x\,\psi_n(x)\,T_H^{(k)}(x).
 \label{eq:pheno-projections}
\end{align}
For the lowest even moments $n=0,2,4,6$, we decompose the perturbative coefficients in powers of $L_Q$,
\begin{align}
 &\sum_{k=0}^{3}\left(\frac{\alpha_s}{\pi}\right)^k c_n^{(k)}
 =c_n^{(0)}+\frac{\alpha_s}{\pi}\bigl(d_{n,1}L_Q+d_{n,0}\bigr)
 \nonumber\\
 &\quad+\left(\frac{\alpha_s}{\pi}\right)^2
 \bigl(f_{n,2}L_Q^2+f_{n,1}L_Q+f_{n,0}\bigr)
 \nonumber\\
 &\quad+\left(\frac{\alpha_s}{\pi}\right)^3
 \bigl(g_{n,3}L_Q^3+g_{n,2}L_Q^2+g_{n,1}L_Q+g_{n,0}\bigr).
 \label{eq:pheno-moment-logs}
\end{align}

\begin{table}[htbp]
\caption{Components of the coefficients $c_n^{(k)}$ for $n=0,2,4,6$ through
N$^3$LO in $\alpha_s$ in the $\overline{\mathrm{MS}}$ scheme, as defined
in Eq.~\eqref{eq:pheno-moment-logs}, for $n_f=3$.}
\label{tab:pheno-moment-coefficients}
\centering
\small
\setlength{\tabcolsep}{3pt}
\begin{tabular*}{\columnwidth}{@{\extracolsep{\fill}}c rrr rrr@{}}
\hline\hline
 & $c_n^{(0)}$ & $d_{n,0}$ & $d_{n,1}$
 & $f_{n,2}$ & $f_{n,1}$ & $f_{n,0}$\\
\hline
$a_0$ & $6$ & $-10$ & $0$ & $0$ & $-22.3964$ & $-63.1580$\\
$a_2$ & $6$ & $8.1944$ & $8.3333$ & $15.1620$ & $54.5783$ & $16.3730$\\
$a_4$ & $6$ & $23.3044$ & $12.1333$ & $25.9181$ & $133.4249$ & $148.3212$\\
$a_6$ & $6$ & $35.5213$ & $14.6714$ & $34.4429$ & $206.5409$ & $294.5604$\\
\hline
\end{tabular*}\par\nointerlineskip
\begin{tabular*}{\columnwidth}{@{\extracolsep{\fill}}c rrrr@{}}
 & $g_{n,3}$ & $g_{n,2}$ & $g_{n,1}$ & $g_{n,0}$\\
\hline
$a_0$ & $0$ & $-51.4238$ & $-334.3565$ & $-599.9044$\\
$a_2$ & $29.7625$ & $195.1234$ & $236.3679$ & $-414.8441$\\
$a_4$ & $56.3480$ & $494.4657$ & $1296.8797$ & $682.2940$\\
$a_6$ & $79.7381$ & $796.1468$ & $2548.3686$ & $2301.7504$\\
\hline\hline
\end{tabular*}
\end{table}

Table~\ref{tab:pheno-moment-coefficients} tabulates the $\overline{\mathrm{MS}}$ coefficients in Eq.~\eqref{eq:pheno-moment-logs} through three loops, with their analytic forms compiled in Appendix~\ref{app:gegenbauer}.
In the asymptotic limit $Q^2\to\infty$, the DA reduces to its asymptotic form, leaving only the $a_0=1$ term in Eq.~\eqref{eq:pheno-gegenbauer}.
Setting $\mu=Q$ and $n_f=3$, we obtain the $\overline{\mathrm{MS}}$ asymptotic prediction
\begin{align}
 &Q^2F_{\gamma\pi}^{\rm asy}(Q^2)
 =\sqrt2 f_\pi\Biggl\{1-\frac53\frac{\alpha_s}{\pi}
 \nonumber\\
 &\quad-\left(\frac{\alpha_s}{\pi}\right)^2
 \frac{60+1645\pi^2+18\pi^4+3900\zeta_3}{2160}
 \nonumber\\
 &\quad+\left(\frac{\alpha_s}{\pi}\right)^3\Biggl[
 \frac{805}{144}-\frac{1175093\pi^2}{93312}
 -\frac{64943\zeta_3}{5184}
 \nonumber\\
 &\qquad-\frac{23077\pi^4}{311040}
 +\frac{20353\pi^2\zeta_3}{7776}
 +\frac{18127\zeta_5}{432}
 \nonumber\\
 &\qquad-\frac{301369\pi^6}{14696640}
 -\frac{115\zeta_3^2}{12}\Biggr]
 +\mathcal O(\alpha_s^4)\Biggr\},
 \label{eq:pheno-asymptotic}
\end{align}
where $\alpha_s\equiv\alpha_s(Q)$. 
The extension to arbitrary $\mu$ follows directly from Eq.~\eqref{eq:app-c0-3}.

\prlheading{\color{blue} Predictions for the photon-to-pion TFF}
For the numerical analysis, we adopt the lattice QCD pion DA inputs from {\tt RQCD}~\cite{Bali:2019RQCD} and {\tt LPC}~\cite{Wang:2026LPC} listed in Table~\ref{tab:pheno-da-inputs}, evolved via the three-loop ERBL kernel~\cite{Braun:2017cih,Chen:2026ThreeLoopEvolution}, together with $f_\pi=131\,\mathrm{MeV}$ and the four-loop $\alpha_s(\mu)$ evaluated with \texttt{FAPT}~\cite{Bakulev:2012sm}.
Central predictions correspond to $\mu^2=\mu_R^2=\mu_F^2=Q^2$, while the error bands encompass scale variations over $Q^2/2\le\mu^2\le 2Q^2$ and the input DA uncertainties.

\begin{table}[t]
\caption{Lattice QCD determinations of the Gegenbauer moments of the leading-twist pion DA in the $\overline{\mathrm{MS}}$ scheme at the reference scale $\mu_0=2$~GeV.}
\label{tab:pheno-da-inputs}
\centering
\setlength{\tabcolsep}{2.8pt}
\begin{tabular}{@{}lcccc@{}}
\hline\hline
 & $a_0(\mu_0)$ & $a_2(\mu_0)$ & $a_4(\mu_0)$ & $a_6(\mu_0)$\\
\hline
{\tt RQCD}~\cite{Bali:2019RQCD}
& 1 & $0.116^{+0.019}_{-0.020}$ & -- & --\\
{\tt LPC}~\cite{Wang:2026LPC}
& 1 & $0.134\pm0.020$
& $0.058\pm0.029$
& $0.029\pm0.018$\\
\hline\hline
\end{tabular}
\end{table}

\begin{figure*}[tp]
\centering
\begin{tabular}{@{}c@{\hspace{0.04\linewidth}}c@{}}
\includegraphics[width=0.48\linewidth]{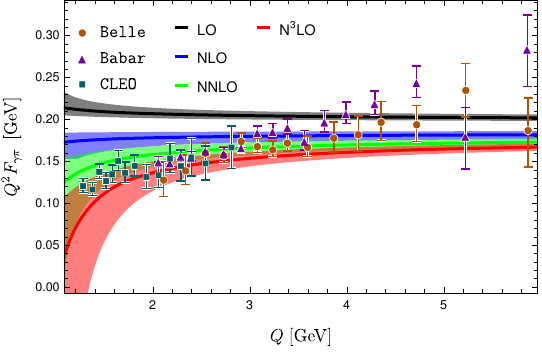} &
\includegraphics[width=0.48\linewidth]{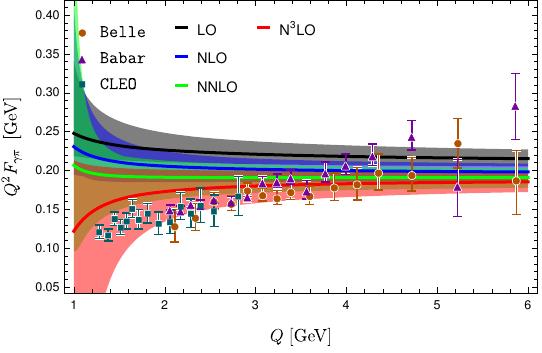} \\[2pt]
{\footnotesize (a) {\tt RQCD}} &
{\footnotesize (b) {\tt LPC}}
\end{tabular}
\caption{Photon-to-pion TFF $Q^2F_{\gamma\pi}(Q^2)$ versus $Q$ at LO, NLO, NNLO, and N$^3$LO accuracy, compared with {\tt CLEO}~\cite{CLEO:1998TFF}, {\tt BaBar}~\cite{BaBar:2009mc}, and {\tt Belle}~\cite{Belle:2012wwz} data. Panels (a) and (b) employ the {\tt RQCD} and {\tt LPC} pion DAs, respectively. Black, blue, green and red curves denote LO, NLO, NNLO, and N$^3$LO predictions.}
\label{fig:tff-single-virtual}
\end{figure*}

Figure~\ref{fig:tff-single-virtual} compares our LO through N$^3$LO predictions with the {\tt CLEO}~\cite{CLEO:1998TFF}, {\tt BaBar}~\cite{BaBar:2009mc}, and {\tt Belle}~\cite{Belle:2012wwz} measurements.
For both lattice DAs, the three-loop correction is negative and diminishes at higher $Q^2$: at $Q^2=4\,\mathrm{GeV}^2$, 
it lowers $Q^2F_{\gamma\pi}(Q^2)$ by about $13\%$ for {\tt RQCD} and $9\%$ for {\tt LPC}, while at $Q^2=16\,\mathrm{GeV}^2$ the shifts reduce to $5\%$ and $4\%$, respectively.
Notably, for the {\tt LPC} input---where LO through NNLO systematically overshoot the data and remain flat or curve upward at low $Q$---the N$^3$LO correction bends the curve downward at small $Q$, bringing the prediction into close agreement with the {\tt CLEO} and {\tt Belle} data across $Q\gtrsim 1.5\,\mathrm{GeV}$.

The milder N$^3$LO shift for {\tt LPC} stems from a partial cancellation among Gegenbauer moments: as seen in Table~\ref{tab:pheno-moment-coefficients}, $g_{0,0}$ and $g_{2,0}$ are negative whereas $g_{4,0}$ and $g_{6,0}$ are positive, so the nonvanishing $a_4$ and $a_6$ in {\tt LPC} partially compensate the negative three-loop shifts from $a_0$ and $a_2$.
At $Q^2=4\,\mathrm{GeV}^2$, the $0.0362$~GeV spread between the two N$^3$LO curves exceeds the three-loop shift for either input, indicating that at N$^3$LO accuracy the pion TFF offers a sensitive probe of higher Gegenbauer moments.
Below $Q\simeq 1.5\,\mathrm{GeV}$, the N$^3$LO scale band widens rapidly as $\alpha_s$ increases, signaling the 
breakdown of fixed order perturbation theory and the growing role of power corrections.
At large $Q\gtrsim 4\,\mathrm{GeV}$, both N$^3$LO predictions agree well with {\tt Belle}, whereas neither reproduces the rapid rise observed by {\tt BaBar}.

\prlheading{\color{blue} Predictions for DVCS in nonsinglet axial channel}
At leading twist, the quark contribution to the axial Compton form factors $\widetilde{\mathcal F}\in\{\widetilde{\mathcal H},\widetilde{\mathcal E}\}$ 
in DVCS factorizes in the generalized Bjorken limit
$Q^2\gg \vert t\vert,  \Lambda_{\text{QCD}}^2$ as~\cite{Radyushkin:1997ki,Ji:1998xh,Collins:1998be,Diehl:2003ny,Belitsky:2005qn} 
\begin{equation}
 \widetilde{\mathcal F}(\xi,t,Q^2)
 =\sum_q e_q^2 \int_{-1}^{1}\!\dd x\,
 C_q^{(-)}(x,\xi)\,\widetilde F^q(x,\xi,t),
 \label{eq:dvcs-factorization}
\end{equation}
where $\widetilde F^q\in\{\widetilde H^q,\widetilde E^q\}$ denote the polarized GPDs. 
Isospin symmetry implies that the isovector combination $\widetilde{\mathcal F}_{\rm NS}\equiv(\widetilde{\mathcal F}^p-\widetilde{\mathcal F}^n)/2=(\widetilde{\mathcal F}^u-\widetilde{\mathcal F}^d)/6$ is free of flavor-singlet and gluon contributions.
By crossing symmetry, the nonsinglet axial coefficient function follows from the photon-to-pion TFF kernel 
in Eq.~\eqref{eq:factorization}
via the analytic continuation $\xi\to\xi-i0$~\cite{Belitsky:1997rh,Belitsky:1999rd,Braun:2021grd},
\begin{equation}
 C_{\rm NS}^{(-)}(x,\xi)
 =\left.\frac{Q^2}{2\xi}\,\mathcal T_H\!\left(\frac{\xi-x}{2\xi},Q^2;\mu\right)\right|_{\xi\to\xi-i0},
 \label{eq:dvcs-continuation}
\end{equation}
which is even in $x$ by charge-conjugation symmetry of $\mathcal T_H$.
The kernel remains purely real in the ERBL region $|x|<\xi$, whereas the $-i0$ prescription generates an imaginary part from the crossover point $|x|=\xi$ and the DGLAP region $|x|>\xi$.
At Born level, $\mathrm{Im}\,\widetilde{\mathcal F}_{\rm NS}$ directly probes the $C$-even isovector GPD combination along $x=\xi$.

For our numerical predictions, we employ the Goloskokov--Kroll GPDs~\cite{Goloskokov:2009ia,Goloskokov:2011rd}, hereafter {\tt GK}, together with the 
polarized {\tt GUMP~1.0} global fit~\cite{Guo:2025GUMP}.
We work with $n_f=3$ and four-loop running from \texttt{FAPT}~\cite{Bakulev:2012sm}, 
evolving the GPDs from $2\,\mathrm{GeV}$ at one, two, and three loops for LO, NLO, and NNLO, respectively, 
while retaining three-loop evolution~\cite{Chen:2026ThreeLoopEvolution} for the N$^3$LO hard coefficient.

\begin{figure*}[t]
\centering
\begin{minipage}[t]{\dimexpr(\textwidth-\columnsep)/2\relax}
\centering
\begin{tabular}{@{}c@{\hspace{0.04\linewidth}}c@{}}
\includegraphics[width=0.48\linewidth]{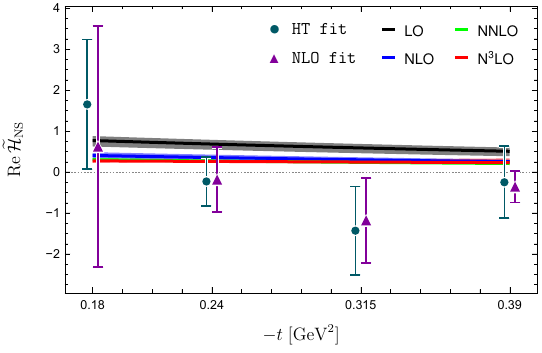} &
\includegraphics[width=0.48\linewidth]{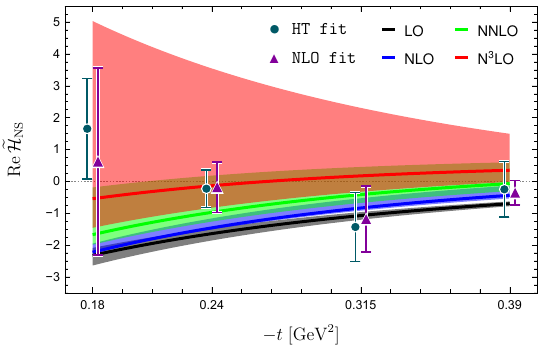} \\[2pt]
{\footnotesize (a) {\tt GK}} &
{\footnotesize (b) {\tt GUMP}~1.0}
\end{tabular}
\caption{Real part of $\widetilde{\mathcal H}_{\rm NS}$ at $x_B=0.36$ and
$Q^2=1.75\,\mathrm{GeV}^2$. Curves correspond to $\mu=Q$; bands span
$Q^2/2\leq\mu_R^2=\mu_F^2\leq 2Q^2$. Circles and triangles denote the Hall~A HT and NLO fits~\cite{Benali:2020HallA}, respectively.}
\label{fig:dvcs-halla}
\par\vspace{12pt}
\begin{tabular}{@{}c@{\hspace{0.04\linewidth}}c@{}}
\includegraphics[width=0.48\linewidth]{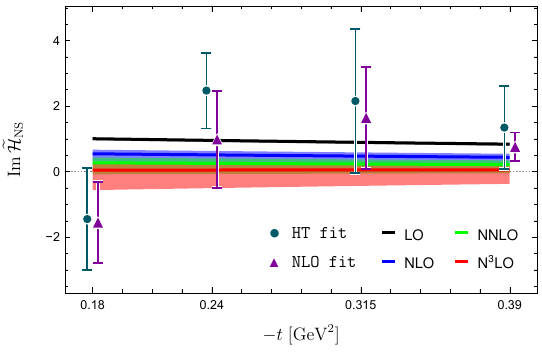} &
\includegraphics[width=0.48\linewidth]{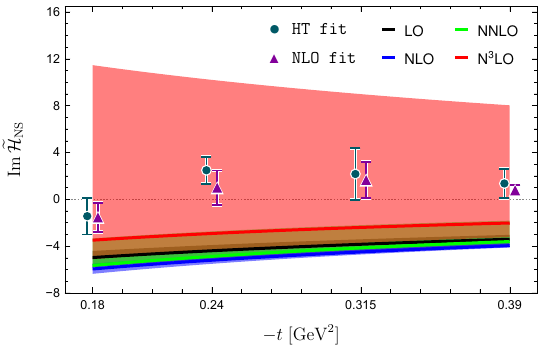} \\[2pt]
{\footnotesize (a) {\tt GK}} &
{\footnotesize (b) {\tt GUMP}~1.0}
\end{tabular}
\caption{Imaginary part of $\widetilde{\mathcal H}_{\rm NS}$ at the same kinematics as in
Fig.~\ref{fig:dvcs-halla}. Both fits employ the identical Hall~A data.}
\label{fig:dvcs-imh}
\end{minipage}%
\hfill%
\begin{minipage}[t]{\dimexpr(\textwidth-\columnsep)/2\relax}
\centering
\begin{tabular}{@{}c@{\hspace{0.04\linewidth}}c@{}}
\includegraphics[width=0.48\linewidth]{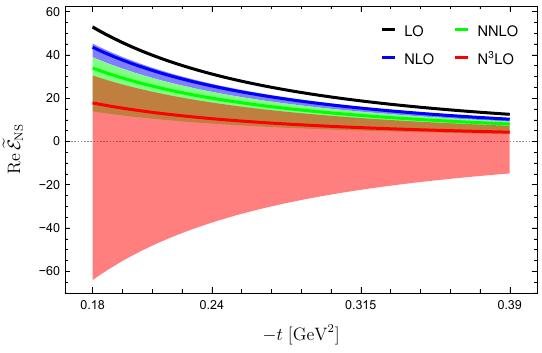} &
\includegraphics[width=0.48\linewidth]{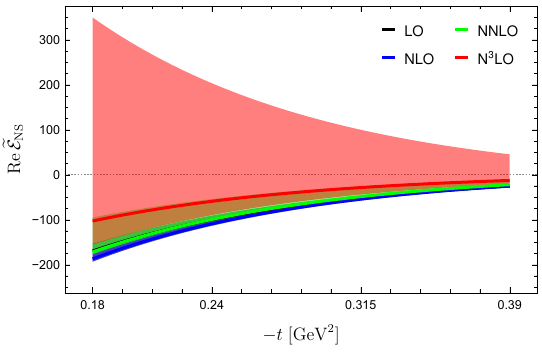} \\[2pt]
{\footnotesize (a) {\tt GK}} &
{\footnotesize (b) {\tt GUMP}~1.0}
\end{tabular}
\caption{Real part of $\widetilde{\mathcal E}_{\rm NS}$ at the kinematics of
Fig.~\ref{fig:dvcs-halla}. The {\tt GK} prediction includes the pion-pole contribution.}
\label{fig:dvcs-ree}
\par\vspace{12pt}
\begin{tabular}{@{}c@{\hspace{0.04\linewidth}}c@{}}
\includegraphics[width=0.48\linewidth]{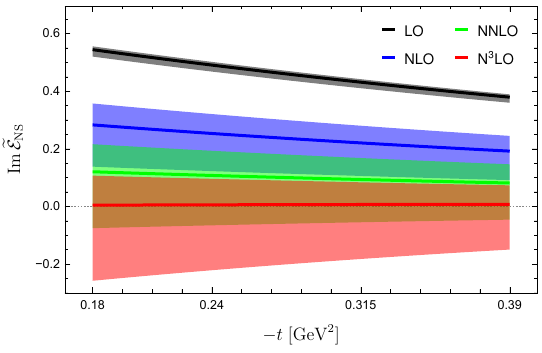} &
\includegraphics[width=0.48\linewidth]{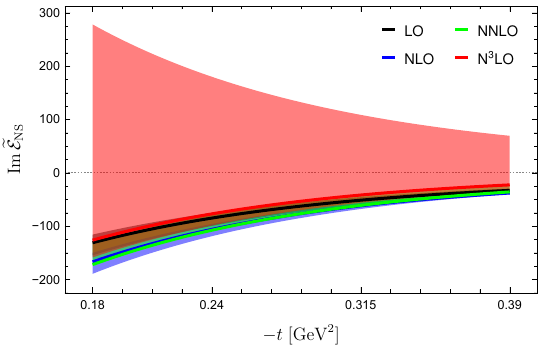} \\[2pt]
{\footnotesize (a) {\tt GK}} &
{\footnotesize (b) {\tt GUMP}~1.0}
\end{tabular}
\caption{Imaginary part of $\widetilde{\mathcal E}_{\rm NS}$ at the same kinematics as in
Fig.~\ref{fig:dvcs-halla}. The pion-pole contribution vanishes for this component.}
\label{fig:dvcs-ime}
\end{minipage}
\end{figure*}

Figures~\ref{fig:dvcs-halla} and~\ref{fig:dvcs-imh} compare our predictions for $\widetilde{\mathcal H}_{\rm NS}$ with the flavor-separated Hall~A extractions~\cite{Benali:2020HallA}, which include kinematic power corrections~\cite{Braun:2014BMMP}.
Within the theoretical and experimental uncertainties, the N$^3$LO predictions are in good agreement with the Hall~A data for both GPD inputs.
At the central scale $\mu=Q$, the three-loop correction suppresses the magnitude of $\mathrm{Im}\,\widetilde{\mathcal H}_{\rm NS}$ in both models, while {\tt GK} and {\tt GUMP~1.0} retain opposite signs reflecting the opposite signs of their isovector GPDs at $x=\xi$.
However, the N$^3$LO scale uncertainties remain sizable---with the bands for $\mathrm{Im}\,\widetilde{\mathcal H}_{\rm NS}$ spanning zero in both models---primarily because the relatively low virtuality $Q^2=1.75\,\mathrm{GeV}^2$ pushes the lower scale variation below $1\,\mathrm{GeV}$, where $\alpha_s(\mu)$ becomes large.
Together with potential dynamical power corrections, this strong scale sensitivity precludes a clean discrimination between the two GPD models at Hall~A kinematics.

Figures~\ref{fig:dvcs-ree} and~\ref{fig:dvcs-ime} present the corresponding predictions for $\widetilde{\mathcal E}_{\rm NS}$, for which flavor-separated Hall~A extractions are not yet available.
In the {\tt GK} model, the purely real pion-pole contribution dominates $\mathrm{Re}\,\widetilde{\mathcal E}_{\rm NS}$ and is significantly reduced at N$^3$LO, whereas the small imaginary part probes only the non-pole GPD; by contrast, {\tt GUMP~1.0} predicts negative real and imaginary parts of comparable magnitude.
As in the $\widetilde{\mathcal H}_{\rm NS}$ channel, the broad N$^3$LO scale bands reflect the low $Q^2$ of Hall~A kinematics, underscoring the need for future flavor-separated DVCS measurements at larger $Q^2$ to tighten constraints on polarized GPDs.

\par \prlheading{\color{blue} Summary}
In this work, we present the first N$^3$LO calculation of the $\gamma^*\gamma\to\pi^0$ TFF at leading twist. The calculation is performed in the KM prescription and converted to the $\overline{\mathrm{MS}}$ scheme. 
The three-loop correction lowers the pion TFF for both the {\tt RQCD} and {\tt LPC} lattice inputs of the pion DA. 
Remarkably, for the {\tt LPC} input---where LO through NNLO systematically overshoot the data and remain flat or curve upward at low $Q$---the N$^3$LO correction drives the curve downward at small $Q$, bringing the prediction into close agreement with the {\tt CLEO} and {\tt Belle} data across $Q\gtrsim 1.5\,\mathrm{GeV}$.

Upon analytical continuation of the hard-scattering kernel, we also present the first N$^3$LO prediction for DVCS in the nonsinglet axial channel.
Within theoretical and experimental uncertainties, our predictions agree reasonably with the Hall~A data for both the {\tt GK} and {\tt GUMP~1.0} GPD inputs.
We note, however, that the {\tt GK} and {\tt GUMP~1.0} inputs yield opposite signs for $\mathrm{Im}\,\widetilde{\mathcal H}_{\rm NS}$, a distinction that persists under scale variation at larger $Q^2$.
Future flavor-separated DVCS measurements at the proposed 22~GeV upgrade of JLab and at the {\tt EIC/EicC} will test this distinction in a regime where the perturbative expansion is better controlled.

\begin{acknowledgments}
We are grateful to Wen Chen for his participation in the early stage of this work, and thank Ze-Long Liu and Zhe-Yu Wang for useful discussions.
The work of F.~F. is supported in part by the NNSFC under Grant No.~12275353.
The work of Y.~J. and G.~T. is supported in part by the NNSFC under Grant No.~12475090.
The work of Y.~L. is supported in part by the NSFC through Grant No.~124B1014. The work of Y.~W. is supported in part by ANR-24-CE31-799.
The work of Y.~Z. is supported in part by the National Natural Science Foundation of China under Grant Nos.~12575078 and 12247103.

During the preparation of this manuscript, the authors employed the large language model {\tt Qwen4-Max} to refine the English presentation, and utilized {\tt GPT-6.3~Astra} to assist with the three-loop renormalization of the distribution amplitude, the collinear subtraction, the streamlining and condensation of the analytic expressions for the hard-scattering kernels, the evaluation of the Gegenbauer projections, and numerical cross checks.
All content generated or modified by these tools has been carefully reviewed and verified for physical and mathematical accuracy by the authors, who take full responsibility for the final version of the manuscript.

\end{acknowledgments}


\onecolumngrid
\raggedbottom
\appendix
\section{Renormalization of the pion DA through three loops}
\label{app:km-da}

\subsection{Renormalization factor and ERBL evolution kernel in the KM scheme}
\label{app:km-z}

\begin{figure}
\centering
\includegraphics[width=0.8\textwidth]{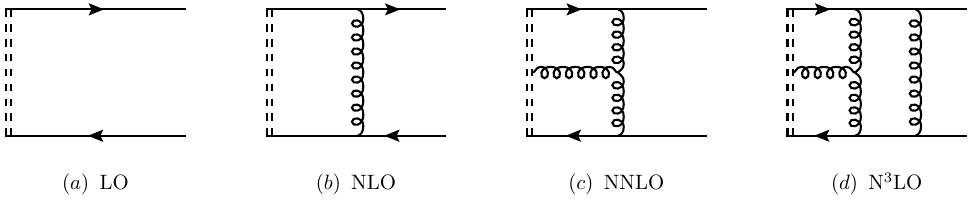}
\caption{Representative Feynman diagrams for the DA of fictitious pion through N$^3$LO. 
The double dashed line denotes the light-like gauge link.}
\label{app:fig:pion-da-feynman-diagrams}
\end{figure}

Following Ref.~\cite{Chen:2026DoubleVirtual}, we define the DA of a massless, collinear, color-singlet, isovector $q\bar q$ pair by
\begin{equation}
 \langle q^\alpha(xp)\bar q_\beta(\bar x p)|
 [\bar q_\rho(zn)[zn,0]q^\sigma(0)]_{\rm KM}|0\rangle
 =\int_0^1\!\dd u\,e^{iuzp^+}\,
 \Phi^{\alpha\sigma}{}_{\rho\beta}(u,x;\mu),
 \label{app:eq:km-lcda-definition}
\end{equation}
where $n^2=0$, $p^+=n\cdot p$, and $[zn,0]$ is the straight Wilson line along $n$. 
The representative Feynman diagrams through N$^3$LO are shown in Fig.~\ref{app:fig:pion-da-feynman-diagrams}.

In the KM scheme~\cite{KraenklManashov2011}, the spinor indices are kept open,
\begin{equation}
 \Phi^{\alpha\sigma}{}_{\rho\beta}(u,x)
 =(\mathcal Z_{\rm KM})^{\lambda\sigma}{}_{\rho\eta}(u,y)
 \mathop{\otimes}\limits_{y}\Phi_{\rm B}^{\alpha\eta}{}_{\lambda\beta}(y,x),
 \label{app:eq:km-da-renormalization}
\end{equation}
where the convolution of two kernels is defined by
\begin{equation}
 (A\mathop{\otimes}\limits_{y} B)(u,x)
 \equiv A(u,y)\mathop{\otimes}\limits_{y}B(y,x)
 =\int_0^1\!\dd y\,A(u,y)B(y,x).
 \label{eq:km-kernel-convolution}
\end{equation}
With $\alpha_s=\alpha_s(\mu)$, the renormalization factor reads
\begin{equation}
 \mathcal Z_{\rm KM}(u,x)=\mathcal Z_{\rm KM}^{(0)}(u,x)
 +\frac{\alpha_s}{\pi}\mathcal Z_{\rm KM}^{(1)}(u,x)
 +\left(\frac{\alpha_s}{\pi}\right)^2\mathcal Z_{\rm KM}^{(2)}(u,x)
 +\left(\frac{\alpha_s}{\pi}\right)^3\mathcal Z_{\rm KM}^{(3)}(u,x)
 +\mathcal O(\alpha_s^4).
 \label{app:eq:km-z-expansion}
\end{equation}
For on-shell quarks all loop integrals in the bare DA are scaleless in dimensional regularization. Hence
\begin{equation}
 \Phi_{\rm B}^{\alpha\sigma}{}_{\rho\beta}(u,x)
 =\delta(u-x)\,\delta^\alpha{}_\rho\delta^\sigma{}_\beta,
 \qquad
 \Phi^{\alpha\sigma}{}_{\rho\beta}(u,x)
 =(\mathcal Z_{\rm KM})^{\alpha\sigma}{}_{\rho\beta}(u,x).
 \label{app:eq:km-onshell-da}
\end{equation}
In $d=4-2\epsilon$ dimensions we use
$(W_0)^{\alpha\sigma}{}_{\rho\beta}=\delta^\alpha{}_\rho\delta^\sigma{}_\beta$ and
$(W_j)^{\alpha\sigma}{}_{\rho\beta}
=(\gamma^{[\mu_1\ldots\mu_j]})^\alpha{}_\rho
 (\gamma_{[\mu_1\ldots\mu_j]})^\sigma{}_\beta$,
where the brackets denote antisymmetrized product with weight $1/j!$. Suppressing the spinor indices, we obtain
\begin{subequations}\label{eq:km-z-results}
\begin{align}
 \mathcal Z_{\rm KM}^{(0)}(u,x)&=\delta(u-x)W_0,\\
 \mathcal Z_{\rm KM}^{(1)}(u,x)&=-\frac{C_F}{2\epsilon}
 \bigl[\theta(x-u)f(u,x)+\theta(u-x)f(\bar u,\bar x)\bigr]_{+,u}W_0
 +\frac{C_F}{8\epsilon}\left[\theta(x-u)\frac{u}{x}+\theta(u-x)\frac{\bar u}{\bar x}\right]W_2,\\
 \mathcal Z_{\rm KM}^{(2)}(u,x)&=\sum_{j=0,2,4}
 \left[\frac{Z_{j,2}(u,x)}{\epsilon^2}+\frac{Z_{j,1}(u,x)}{\epsilon}\right]W_j,\\
 \mathcal Z_{\rm KM}^{(3)}(u,x)&=\sum_{j=0,2,4,6}
 \left[\frac{Z^{(3)}_{j,3}(u,x)}{\epsilon^3}
 +\frac{Z^{(3)}_{j,2}(u,x)}{\epsilon^2}+\frac{Z^{(3)}_{j,1}(u,x)}{\epsilon}\right]W_j .
 \label{eq:km-z-three}
\end{align}
\end{subequations}
Here $\bar u=1-u$, $\bar x=1-x$, and $f(u,x)=(u/x)[1+1/(x-u)]$, with the plus prescription acting on $u$.
The two-loop coefficients $Z_{j,k}(u,x)$ are given in Appendix~B of Ref.~\cite{Chen:2026DoubleVirtual}.
The complete analytic expression for $\mathcal Z_{\rm KM}^{(3)}(u,x)$ in Eq.~\eqref{eq:km-z-three} is too lengthy to be displayed here; it is provided in the ancillary file \texttt{KMZ3.m}.

The ERBL kernel with open spinor indices is
\begin{equation}
 (\mathbb V_{\rm KM})^{\alpha\sigma}{}_{\rho\beta}(u,x)
 =\lim_{\epsilon\to0}\int_0^1\!\dd y\,
 \left[\mu^2\frac{\dd}{\dd\mu^2}
 (\mathcal Z_{\rm KM})^{\lambda\sigma}{}_{\rho\eta}(u,y)\right]
 (\mathcal Z_{\rm KM}^{-1})^{\alpha\eta}{}_{\lambda\beta}(y,x).
 \label{eq:km-v-def}
\end{equation}
The four-dimensional pion projection gives
\begin{equation}
 (\mathbb P_4\mathbb V_{\rm KM})(u,x)
 \equiv\frac{1}{4n\cdot p}
 (\!\not\!n\gamma_5)^\rho{}_\sigma
 (\mathbb V_{\rm KM})^{\alpha\sigma}{}_{\rho\beta}(u,x)
 (\gamma_5\!\not\!p)^\beta{}_\alpha
 =V_{\pi,\rm KM}(u,x).
 \label{eq:km-pion-projector}
\end{equation}
With $\mathbb P_4[W_0,W_2,W_4,W_6]=[1,0,-24,0]$ and
$V_{\pi,\rm KM}(u,x;\alpha_s)=\sum_{\ell\geq0}(\alpha_s/\pi)^{\ell+1}V_{\pi,\rm KM}^{(\ell)}(u,x)$, our results are
\begin{subequations}\label{eq:km-v-pion}
\begin{align}
 V_{\pi,\rm KM}^{(0)}(u,x)&=\frac{C_F}{2}
 \bigl[\theta(x-u)f(u,x)+\theta(u-x)f(\bar u,\bar x)\bigr]_{+,u},\\
 V_{\pi,\rm KM}^{(1)}(u,x)&=-2\bigl[Z_{0,1}(u,x)-24Z_{4,1}(u,x)+28Z_{4,2}(u,x)\bigr],\\
 V_{\pi,\rm KM}^{(2)}(u,x)&=-3\bigl[Z^{(3)}_{0,1}(u,x)-24Z^{(3)}_{4,1}(u,x)
 +28Z^{(3)}_{4,2}(u,x)+384Z^{(3)}_{6,2}(u,x)-384Z^{(3)}_{6,3}(u,x)\bigr]
 \nonumber\\
 &-28\Bigl[V_{\pi,\rm KM}^{(0)}(u,y)\mathop{\otimes}\limits_{y} Z_{4,1}(y,x)
 +2Z_{4,1}(u,y)\mathop{\otimes}\limits_{y} V_{\pi,\rm KM}^{(0)}(y,x)\Bigr]
 -2\beta_0\bigl[7Z_{4,1}(u,x)+Z_{4,2}(u,x)\bigr].
 \label{eq:km-v-three}
\end{align}
\end{subequations}
Here $\beta_0=(11N_c-2n_f)/3$ and $V_{\pi,\rm KM}^{(0)}(u,x)=V_{\pi,\overline{\rm MS}}^{(0)}(u,x)$.

\subsection{Conversion from the KM to the \texorpdfstring{$\overline{\mathrm{MS}}$}{MS-bar} scheme}
\label{app:km-conversion}

The DAs of a fictitious pion in the two schemes are related by~\cite{Chen:2026DoubleVirtual}
\begin{equation}
 \begin{aligned}
 \Phi_{\pi,\rm KM}(u;\mu)
 &=\mathcal R(u,x)\mathop{\otimes}\limits_{x}
 \Phi_{\pi,\overline{\rm MS}}(x;\mu),\\
 \mathcal R(u,x)
 &=\lim_{\epsilon\to0}\left[(\mathbb P_d\mathcal Z_{\rm KM})(u,y)
 \mathop{\otimes}\limits_{y}Z_{\overline{\rm MS}}^{-1}(y,x)\right].
 \end{aligned}
 \label{eq:km-r-definition}
\end{equation}
Here $Z_{\overline{\rm MS}}(u,x)$ denotes the renormalization factor of the projected nonsinglet operator. Since the projection in Eq.~\eqref{eq:km-pion-projector} involves two $\gamma_5$ matrices, naive dimensional regularization (NDR) yields
\begin{equation}
 \mathbb P_d[W_0,W_2,W_4,W_6]
 =\bigl[1,-(d-1)(d-4),(d-1)(d-2)(d-3)(d-8),
 -(d-1)(d-2)(d-3)(d-4)(d-5)(d-12)\bigr].
 \label{eq:km-pd}
\end{equation}
The finite conversion kernel reads
\begin{equation}
 \mathcal R(u,x)=\delta(u-x)+\frac{\alpha_s}{\pi}R^{(1)}(u,x)
 +\left(\frac{\alpha_s}{\pi}\right)^2R^{(2)}(u,x)
 +\left(\frac{\alpha_s}{\pi}\right)^3R^{(3)}(u,x)+\mathcal O(\alpha_s^4),
 \label{eq:km-r-expansion}
\end{equation}
with
\begin{subequations}\label{eq:km-r-results}
\begin{align}
 R^{(1)}(u,x)&=\frac{3C_F}{4}\left[
 \theta(x-u)\frac{u}{x}+\theta(u-x)\frac{\bar u}{\bar x}\right],\\
 R^{(2)}(u,x)&=6Z_{2,1}(u,x)+76Z_{4,1}(u,x)
 +\left(\frac{11}{48}C_F C_A-\frac{1}{12}C_F T_F n_f\right)
 \left[\theta(x-u)\frac{u}{x}+\theta(u-x)\frac{\bar u}{\bar x}\right]
 \nonumber\\
 &+\frac{5C_F^2}{32}\Biggl[
 \theta(x-u)\left(\frac{u}{x}+\frac{\bar u}{x}\ln\bar u+\frac{u}{\bar x}\ln x\right)
 +\theta(u-x)\left(\frac{\bar u}{\bar x}
 +\frac{u}{\bar x}\ln u+\frac{\bar u}{x}\ln\bar x\right)\Biggr],\\
 R^{(3)}(u,x)&=6Z^{(3)}_{2,1}(u,x)+76Z^{(3)}_{4,1}(u,x)+96Z^{(3)}_{6,1}(u,x)
 -4Z^{(3)}_{2,2}(u,x)-52Z^{(3)}_{4,2}(u,x)-136Z^{(3)}_{6,2}(u,x)
 \nonumber\\
 &-16Z^{(3)}_{4,3}(u,x)-360Z^{(3)}_{6,3}(u,x)-\bigl[4Z_{2,1}(u,y)+52Z_{4,1}(u,y)+16Z_{4,2}(u,y)\bigr]
 \mathop{\otimes}\limits_{y} V_{\pi,\overline{\rm MS}}^{(0)}(y,x)
 \nonumber\\
 &-\frac{1}{3}R^{(1)}(u,y)
 \mathop{\otimes}\limits_{y} V_{\pi,\overline{\rm MS}}^{(1)}(y,x).
 \label{eq:km-r-three}
\end{align}
\end{subequations}

Since the physical form factor $F_{\gamma\pi}(Q^2)$ is independent of the factorization scheme, the finite renormalization of the pion DA necessitates a compensating transformation of the hard-scattering kernel:
\begin{align}
 \mathcal T_{H,\overline{\rm MS}}(x,Q^2)
 =\mathcal T_{H,\rm KM}(u,Q^2)\mathop{\otimes}\limits_{u}
 \mathcal R(u,x).
 \label{eq:km-hard-conversion}
\end{align}
 

\section{Hard-scattering kernel through three loops}
\label{app:kernel}

In this appendix, we collect the analytic expressions for the hard-scattering coefficients $T_{H,\overline{\mathrm{MS}}}^{(k)}(x,L_Q)$ ($k=0,1,2,3$) in Eq.~\eqref{eq:hard-expansion}, together with their differences from $T_{H,\mathrm{KM}}^{(k)}(x,L_Q)$ and the three-loop endpoint expansion.
We set $N_c=3$ (so $C_F=4/3$), $n_f=3$, $\mu_R=\mu_F=\mu$, and $L_Q=\ln(\mu^2/Q^2)$.
We suppress the argument $x$ of the harmonic polylogarithms $H_{m_1,\ldots,m_r}(x)$~\cite{Remiddi:1999ew} and write $\zeta_k=\zeta(k)$.
A string of $m-1$ zeros followed by a one is abbreviated by the index $m$, e.g., $H_{3,1}=H_{0,0,1,1}$.
In each equality below, the operation $(x\leftrightarrow\xb)$ acts on the entire expression within braces, including the arguments of the logarithms and harmonic polylogarithms.

At tree level and one loop, the hard-scattering coefficients read
\begingroup
\footnotesize
\allowdisplaybreaks[4]
\setlength{\jot}{0.8pt}
\begin{subequations}\label{eq:app-lo-nlo}
\begin{align}
 T_H^{(0)}(x)
 &=\frac{1}{x\xb},
 \label{eq:app-lo}\\
 T_{H,\overline{\mathrm{MS}}}^{(1)}(x,L_Q)
 &=T_{H,\mathrm{KM}}^{(1)}(x,L_Q)-\frac{\ln\xb}{x}-\frac{\ln x}{\xb}
 \nonumber\\
 &=\Biggl\{\frac{1}{3x}\Bigl[-9+\ln^2 x-\ln\xb-(3+2\ln x)L_Q\Bigr]\Biggr\}+(x\leftrightarrow\xb).
 \label{eq:app-nlo}
\end{align}
\end{subequations}
\endgroup
At two loops,
\begingroup
\footnotesize
\allowdisplaybreaks[4]
\setlength{\jot}{1pt}
\begin{subequations}\label{eq:app-hard-two}
\begin{align}
 &T_{H,\overline{\mathrm{MS}}}^{(2)}(x,L_Q)
 \nonumber\\*
 &\quad=T_{H,\mathrm{KM}}^{(2)}(x,L_Q)+\Biggl\{\frac{1}{72x}\Bigl[24L_Q(\ln^2\xb+\ln\xb)-(75-46\zeta_2)\ln\xb-45H_{2}+3H_{1,0}+24\ln^2\xb\nonumber\\
 &\qquad\quad{}-24H_{2,1}-30H_{1,2}-22H_{1,1,0}-8\ln^3\xb\Bigr]\Biggr\}+(x\leftrightarrow\xb)
 \label{eq:app-conversion-two}\\
 &\quad=\Biggl\{\frac{L_Q^2}{72x}\Bigl[-45-6\ln x+16\ln\xb+16\ln^2 x+16H_{1,0}\Bigr]\nonumber\\
 &\qquad{}+\frac{L_Q}{72x}\Bigl[-327-84\ln x+198\ln\xb+30\ln^2 x-44H_{1,0}-8\ln^2\xb-8H_{3}+8H_{2,0}\nonumber\\
 &\qquad\quad{}-16\ln^3 x+32H_{1,1,0}+\zeta_2(72\ln x-32\ln\xb-60)-8\zeta_3\Bigr]\nonumber\\
 &\qquad{}+\frac{1}{288x}\Bigl[-3227-712\ln x+1156\ln\xb+32H_{2}+168\ln^2 x-640H_{1,0}-276\ln^2\xb-16H_{1,2}\nonumber\\
 &\qquad\quad{}-72\ln^3 x+176H_{1,0,0}-136H_{1,1,0}+\frac{32}{3}\ln^3\xb+64H_{4}-16H_{1,3}+48H_{2,2}-32H_{3,0}-32H_{3,1}\nonumber\\
 &\qquad\quad{}-16H_{1,1,2}-32H_{1,2,0}-176H_{2,0,0}-96H_{2,1,0}+16\ln^4 x-64H_{1,0,0,0}-80H_{1,1,0,0}+80H_{1,1,1,0}\nonumber\\
 &\qquad\quad{}+\zeta_2(192\ln x+136\ln\xb-96H_{2}-144\ln^2 x-32H_{1,0}+40\ln^2\xb-704)\nonumber\\
 &\qquad\quad{}+\zeta_3(1136\ln x+128\ln\xb+1464)+244\zeta_4\Bigr]+\frac{1}{3}\Bigl[\zeta_2\ln x-H_{3}+H_{2,0}\Bigr]\Biggr\}+(x\leftrightarrow\xb).\label{eq:app-msbar-two}
\end{align}
\end{subequations}
\endgroup

At three loops, the analytic result reads
\begingroup
\footnotesize
\allowdisplaybreaks[4]
\setlength{\jot}{0.8pt}
\begin{subequations}\label{eq:app-hard}
\begin{align}
 &T_{H,\overline{\mathrm{MS}}}^{(3)}(x,L_Q)
 \nonumber\\*
 &\quad=T_{H,\mathrm{KM}}^{(3)}(x,L_Q)+\Biggl\{\frac{L_Q^2}{72x}\Bigl[7\ln\xb+19\ln^2\xb+16H_{1,2}-\frac{16}{3}\ln^3\xb+16\zeta_2\ln\xb\Bigr]\nonumber\\
 &\qquad{}+\frac{L_Q}{216x}\Bigl[-146\ln\xb+45H_{2}+683H_{1,0}+627\ln^2\xb-66H_{2,1}-54H_{1,0,0}-126H_{1,2}-2H_{1,1,0}\nonumber\\
 &\qquad\quad{}-78\ln^3\xb-48H_{2,2}-96H_{2,1,1}-144H_{1,3}+12H_{1,2,0}-60H_{1,2,1}+44H_{1,1,0,0}\nonumber\\
 &\qquad\quad{}-72H_{1,1,2}+36H_{1,1,1,0}+12\ln^4\xb+\zeta_2\bigl(170\ln\xb-108\ln^2\xb\bigr)-28\zeta_3\ln\xb\Bigr]\nonumber\\
 &\qquad{}+\frac{1}{2592x}\Bigl[-27816\ln\xb-6942H_{2}+27164H_{1,0}+14498\ln^2\xb-102H_{3}+702H_{2,0}-5784H_{2,1}-8484H_{1,0,0}-13014H_{1,2}\nonumber\\
 &\qquad\quad{}+2998H_{1,1,0}-\frac{8548}{3}\ln^3\xb+1080H_{4}-420H_{3,0}+1624H_{3,1}+1604H_{2,2}+452H_{2,1,0}-2072H_{2,1,1}\nonumber\\
 &\qquad\quad{}+968H_{1,0,0,0}+2740H_{1,3}-112H_{1,2,0}-4679H_{1,2,1}+1168H_{1,1,0,0}-279H_{1,1,2}-642H_{1,1,1,0}+306\ln^4\xb\nonumber\\
 &\qquad\quad{}+432(H_{4,1}+H_{2,1,1,0})+912(H_{3,2}-H_{1,2,1,1}+H_{1,1,1,0,0})-72H_{3,1,0}+1152H_{3,1,1}+816(H_{2,3}+H_{2,1,2})\nonumber\\
 &\qquad\quad{}+24H_{2,2,0}+384H_{2,2,1}-1728H_{2,1,1,1}+1508H_{1,4}+407H_{1,3,0}-312H_{1,3,1}-427H_{1,2,0,0}+1178H_{1,2,2}\nonumber\\
 &\qquad\quad{}+1286H_{1,2,1,0}-528H_{1,1,0,0,0}+96H_{1,1,3}+1688H_{1,1,2,0}-3456H_{1,1,2,1}-\frac{144}{5}\ln^5\xb+1072H_{1,1,1,2}\nonumber\\
 &\qquad\quad{}+2064H_{1,1,1,1,0}+\zeta_2\bigl(3452\ln\xb+876H_{2}+256H_{1,0}-\frac{5721}{2}\ln^2\xb-24H_{3}+960H_{2,1}+156H_{1,0,0}\nonumber\\
 &\qquad\quad{}+1510H_{1,2}+2264H_{1,1,0}+\frac{1448}{3}\ln^3\xb\bigr)+\zeta_3\bigl(-5135\ln\xb-48H_{2}-242H_{1,0}-1872\ln^2\xb\bigr)-3979\zeta_4\ln\xb\Bigr]\nonumber\\
 &\qquad{}+\frac{1}{648}\Bigl[-158(H_{3}-H_{2,0})+14(H_{4}-H_{3,1}-H_{2,0,0}+H_{2,1,0})+\zeta_2\bigl(158\ln x-7\ln^2 x\bigr)+49\zeta_4\Bigr]\Biggr\}+(x\leftrightarrow\xb)\label{eq:app-conversion}\\
 &\quad=\Biggl\{\frac{L_Q^3}{2592x\xb}\Bigl[-945+(108+868x)\ln x+(720-912x)\ln^2 x\nonumber\\
 &\qquad\quad{}+848xH_{2}-128\xb\ln^3 x-256\xb H_{2,0}+384xH_{2,1}-424\zeta_2-448\zeta_3\Bigr]\nonumber\\
 &\qquad{}+\frac{L_Q^2}{432x\xb}\Bigl[-\frac{8253}{4}-(6-3109x)\ln x+(939-1573x)\ln^2 x+(120+118x)H_{2}-\frac{684-812x}{3}\ln^3 x\nonumber\\
 &\qquad\quad{}-(60+332x)H_{3}-(36+28x)H_{2,0}+(64+40x)H_{2,1}+32\xb\ln^4 x+(64-128x)H_{4}-32\xb H_{3,0}\nonumber\\
 &\qquad\quad{}-(32+224x)H_{3,1}-32\xb H_{2,0,0}+(32-192x)H_{2,2}-(192-224x)H_{2,1,0}+64xH_{2,1,1}\nonumber\\
 &\qquad\quad{}+\zeta_2\bigl(-344+(780-1004x)\ln x-288\xb\ln^2 x-(224-64x)H_{2}\bigr)+\zeta_3\bigl(-46+288\xb\ln x\bigr)+216\zeta_4\Bigr]\nonumber\\
 &\qquad{}+\frac{L_Q}{432x\xb}\Bigl[-\frac{39203}{4}-(1084-19191x)\ln x+(2056-5321x)\ln^2 x+(2250-7308x)H_{2}-\frac{3006-4558x}{3}\ln^3 x\nonumber\\
 &\qquad\quad{}-(464-540x)H_{3}+(304-688x)H_{2,0}+(1200-3000x)H_{2,1}+(156-180x)\ln^4 x+(396+580x)H_{4}\nonumber\\
 &\qquad\quad{}+(318-592x)H_{3,0}-(156+144x)H_{3,1}-(738-1052x)H_{2,0,0}+(180-188x)H_{2,2}-(40+60x)H_{2,1,0}\nonumber\\
 &\qquad\quad{}+(192-560x)H_{2,1,1}-16\xb\ln^5 x-(288-512x)H_{5}-(336-352x)H_{4,0}+(192+240x)H_{4,1}\nonumber\\
 &\qquad\quad{}+(928-912x)H_{3,0,0}-(168-408x)H_{3,2}+(264-312x)H_{3,1,0}-(96+320x)H_{3,1,1}+512\xb H_{2,0,0,0}\nonumber\\
 &\qquad\quad{}-(152-344x)H_{2,3}+(128-80x)H_{2,2,0}+(64-474x)H_{2,2,1}+(408-456x)H_{2,1,0,0}+(48+126x)H_{2,1,2}\nonumber\\
 &\qquad\quad{}-(352-348x)H_{2,1,1,0}-192xH_{2,1,1,1}+\zeta_2\bigl(-126+(4520-6636x)\ln x-(1068-1144x)\ln^2 x\nonumber\\
 &\qquad\quad{}-(28-136x)H_{2}+\frac{864-848x}{3}\ln^3 x+(296-72x)H_{3}+(296-200x)H_{2,0}-(400-162x)H_{2,1}\bigr)+\zeta_3\bigl(4872\nonumber\\
 &\qquad\quad{}+(4632-5516x)\ln x-(1408-1384x)\ln^2 x+(264-590x)H_{2}\bigr)-\zeta_4\bigl(110+3424\xb\ln x\bigr)+1185\zeta_2\zeta_3-4221\zeta_5\Bigr]\nonumber\\
 &\qquad{}+\frac{L_Q}{18}\Bigl[-27(H_{3}-H_{2,0})+4(H_{4}-H_{3,1}-H_{2,0,0}+H_{2,1,0})+\zeta_2\bigl(27\ln x-2\ln^2 x\bigr)+14\zeta_4\Bigr]\nonumber\\
 &\qquad{}+\frac{1}{1296x\xb}\Bigl[-\frac{840961}{16}-\frac{21851-221644x}{2}\ln x+\frac{6456-52673x}{2}\ln^2 x+(14418-61452x)H_{2}-\frac{22500-43187x}{6}\ln^3 x\nonumber\\
 &\qquad\quad{}-(4685-23283x)H_{3}+(1830-4563x)H_{2,0}+(8340-28287x)H_{2,1}+\frac{4995-7351x}{6}\ln^4 x\nonumber\\
 &\qquad\quad{}+(2424-2230x)H_{4}+(2206-7625x)H_{3,0}-(2546-7568x)H_{3,1}-(8106-16133x)H_{2,0,0}\nonumber\\
 &\qquad\quad{}+(1812-2684x)H_{2,2}-(258-1464x)H_{2,1,0}+(4264-12880x)H_{2,1,1}-\frac{540-612x}{5}\ln^5 x\nonumber\\
 &\qquad\quad{}-(2640+646x)H_{5}-(1014-1745x)H_{4,0}+(1084+672x)H_{4,1}+(2316-1247x)H_{3,0,0}-(1236-632x)H_{3,2}\nonumber\\
 &\qquad\quad{}+(2270-2108x)H_{3,1,0}-(684-72x)H_{3,1,1}+(4476-6276x)H_{2,0,0,0}-(448-1058x)H_{2,3}\nonumber\\
 &\qquad\quad{}+(1228-1780x)H_{2,2,0}-(382-727x)H_{2,2,1}-(1788-1626x)H_{2,1,0,0}+(900-1147x)H_{2,1,2}\nonumber\\
 &\qquad\quad{}-(134+48x)H_{2,1,1,0}+(640-3152x)H_{2,1,1,1}+8\xb\ln^6 x+(1152-1632x)H_{6}+(2824-2632x)H_{5,0}\nonumber\\
 &\qquad\quad{}-(840-368x)H_{5,1}-(1896-1656x)H_{4,0,0}+(424-782x)H_{4,2}-(784-928x)H_{4,1,0}+(576+836x)H_{4,1,1}\nonumber\\
 &\qquad\quad{}-(5184-5136x)H_{3,0,0,0}+(140+524x)H_{3,3}-(316-414x)H_{3,2,0}-(340-1840x)H_{3,2,1}-(104-108x)H_{3,1,0,0}\nonumber\\
 &\qquad\quad{}-(824-870x)H_{3,1,2}+(1700-1458x)H_{3,1,1,0}-(288+176x)H_{3,1,1,1}-2096\xb H_{2,0,0,0,0}-(100-566x)H_{2,4}\nonumber\\
 &\qquad\quad{}+(1892-2034x)H_{2,3,0}-(492-1452x)H_{2,3,1}-(200+28x)H_{2,2,0,0}+(332+370x)H_{2,2,2}\nonumber\\
 &\qquad\quad{}+(854-1388x)H_{2,2,1,0}+(96-1662x)H_{2,2,1,1}-(456-600x)H_{2,1,0,0,0}-(508-1562x)H_{2,1,3}\nonumber\\
 &\qquad\quad{}+(194-272x)H_{2,1,2,0}+(16+1432x)H_{2,1,2,1}+(2436-2498x)H_{2,1,1,0,0}-(8-524x)H_{2,1,1,2}\nonumber\\
 &\qquad\quad{}-(104+156x)H_{2,1,1,1,0}-1152xH_{2,1,1,1,1}+\zeta_2\bigl(1484+(15409-22495x)\ln x-(7212-7530x)\ln^2 x\nonumber\\
 &\qquad\quad{}-(316-5660x)H_{2}+(1260-1263x)\ln^3 x+(2286-1916x)H_{3}+(214-726x)H_{2,0}-(742-3299x)H_{2,1}\nonumber\\
 &\qquad\quad{}-(216-210x)\ln^4 x+(144-28x)H_{4}+(916-1212x)H_{3,0}+(2464-1376x)H_{3,1}+(1320-1516x)H_{2,0,0}\nonumber\\
 &\qquad\quad{}+(1216-304x)H_{2,2}+(1424-1438x)H_{2,1,0}-(96-384x)H_{2,1,1}\bigr)+\zeta_3\bigl(50920+(35802-49102x)\ln x\nonumber\\
 &\qquad\quad{}-(9504-10128x)\ln^2 x+(9458-6245x)H_{2}+(1960-1928x)\ln^3 x-(2792-5074x)H_{3}-(2872-3756x)H_{2,0}\nonumber\\
 &\qquad\quad{}-(1456-816x)H_{2,1}\bigr)+\zeta_4\bigl(-\frac{18795}{2}+(333-1748x)\ln x+(5136-4734x)\ln^2 x+\frac{12172-14429x}{2}H_{2}\bigr)\nonumber\\
 &\qquad\quad{}+\zeta_2\zeta_3\bigl(\frac{6513}{2}-(8616-8652x)\ln x\bigr)-\zeta_5\bigl(30070+(17664-16284x)\ln x\bigr)-\frac{238439}{48}\zeta_6-\frac{3819}{2}\zeta_3^2\Bigr]\nonumber\\
 &\qquad{}+\frac{1}{2592}\Bigl[-12036(H_{3}-H_{2,0})+7426H_{4}-3888(H_{3,0}-H_{2,2})-3538(H_{3,1}+H_{2,0,0})-350H_{2,1,0}\nonumber\\
 &\qquad\quad{}-10362(H_{4,0}-H_{2,1,2})+576(H_{4,1}-H_{3,1,1}+H_{2,0,0,0}+H_{2,1,0,0})+9786H_{3,0,0}+864(H_{3,2}-H_{2,2,0})\nonumber\\
 &\qquad\quad{}+320H_{3,1,0}-1472H_{2,3}-8634H_{2,2,1}-1152H_{2,1,1,0}+\zeta_2\bigl(12036\ln x-1769\ln^2 x+96\ln^3 x-1136H_{3}+1744H_{2,0}\nonumber\\
 &\qquad\quad{}-10938H_{2,1}\bigr)+\zeta_3\bigl(11664\ln x+8058\ln^2 x+45794H_{2}\bigr)-\zeta_4\bigl(12889+57420\ln x\bigr)+8890\zeta_2\zeta_3+11680\zeta_5\Bigr]\nonumber\\
 &\qquad{}+\frac{1}{1296x^2}\Bigl[812\ln^2\xb-1624(H_{2,1}-H_{1,2})+490(H_{1,1,0}-H_{2,1,0}+H_{1,2,0})+H_{1,3}\nonumber\\
 &\qquad\quad{}+796(H_{1,2,1}-H_{1,1,2})-H_{1,1,0,0}-80(H_{2,2,1}-H_{2,1,2}-H_{1,3,1}-H_{1,2,1,1}+H_{1,1,3}+H_{1,1,2,1})\nonumber\\
 &\qquad\quad{}-880(H_{1,2,1,0}-H_{1,1,2,0})+\zeta_2\bigl(-490(\ln\xb+H_{2})-H_{1,0}-960H_{1,2}+\frac{40}{3}\ln^3\xb\bigr)\nonumber\\
 &\qquad\quad{}+\zeta_3\bigl(6804+2940\ln x+3795\ln\xb+480H_{2}+5280H_{1,0}+960\ln^2\xb\bigr)-\zeta_4\bigl(245-400\ln\xb\bigr)\Bigr]\nonumber\\
 &\qquad{}+\frac{7}{1296x^3}\Bigl[232(H_{1,2,1}-H_{1,1,2})+70(H_{1,2,1,0}-H_{1,1,2,0})+70\zeta_2H_{1,2}\nonumber\\
 &\qquad\quad{}+\zeta_3\bigl(1392\ln\xb-420H_{1,0}-70\ln^2\xb\bigr)-35\zeta_4\ln\xb\Bigr]\Biggr\}+(x\leftrightarrow\xb).\label{eq:app-msbar}
\end{align}
\end{subequations}
\endgroup

Expanding Eq.~\eqref{eq:app-msbar} in the limit $x\to 0$, we find that all apparent $1/x^3$ and $1/x^2$ singularities cancel identically in the three-loop hard-scattering kernel, leaving only the $1/x$ terms.
With $\mu=Q$ ($L_Q=0$), we explicitly have
\begingroup
\footnotesize
\allowdisplaybreaks[4]
\setlength{\jot}{0.8pt}
\begin{align}
 T_H^{(3)}(x)\Big|_{\mu=Q}
 &\xrightarrow{x\to 0}
 \frac{1}{x}\Biggl[\frac{\ln^6 x}{162}-\frac{\ln^5 x}{12}
 +\left(\frac{185}{288}-\frac{\zeta_2}{6}\right)\ln^4 x
 \nonumber\\
 &\qquad\quad+\left(-\frac{625}{216}+\frac{35\zeta_2}{36}
 +\frac{245\zeta_3}{162}\right)\ln^3 x
 +\left(\frac{269}{108}-\frac{601\zeta_2}{108}
 -\frac{22\zeta_3}{3}+\frac{107\zeta_4}{27}\right)\ln^2 x
 \nonumber\\
 &\qquad\quad+\left(-\frac{21851}{2592}+\frac{107\zeta_2}{9}
 +\frac{3301\zeta_3}{108}+\frac{37\zeta_4}{144}
 -\frac{359\zeta_2\zeta_3}{54}-\frac{368\zeta_5}{27}\right)\ln x
 \nonumber\\
 &\qquad\quad-\frac{840961}{10368}-\frac{10955\zeta_2}{324}
 +\frac{92735\zeta_3}{1296}+\frac{16865\zeta_4}{864}
 +\frac{655\zeta_2\zeta_3}{72}-\frac{4205\zeta_5}{108}
 -\frac{3641\zeta_6}{324}-\frac{509\zeta_3^2}{324}\Biggr].
 \label{eq:endpoint-at-Q}
\end{align}
\endgroup
We have verified that this expression is exactly reproduced by the endpoint factorization in Eq.~\eqref{eq:endpoint-factorization},
with the quark form factor and radiative jet function as inputs.

\section{Gegenbauer projections of the photon-to-pion TFF}
\label{app:gegenbauer}

In this Appendix, we present the analytic expressions for the convolutions of the various Gegenbauer polynomials with the
hard-scattering kernel in the $\overline{\mathrm{MS}}$ scheme:
\begin{equation}
 c_n^{(k)}(L_Q)
 =\int_0^1\!\dd x\,\psi_n(x)\,T_{H,\overline{\mathrm{MS}}}^{(k)}(x,L_Q),
 \label{eq:app-cn-def}
\end{equation}
as defined in Eqs.~\eqref{eq:pheno-gegenbauer} and~\eqref{eq:pheno-projections}; these provide the exact counterparts of the numerical entries listed in Table~\ref{tab:pheno-moment-coefficients}.
By charge-conjugation invariance, only even Gegenbauer moments contribute to the pion DA, and all odd projections $c_n^{(k)}$ vanish identically.
At tree level, Eq.~\eqref{eq:tree-kernel} yields $c_n^{(0)}=6$ for all even $n$.

For $n=0,2,4,6$, the one-, two-, and three-loop $\overline{\mathrm{MS}}$ coefficients are
\begingroup
\footnotesize
\allowdisplaybreaks[4]
\setlength{\jot}{0.8pt}
\setlength{\abovedisplayskip}{3pt plus 0.5pt minus 2pt}
\setlength{\belowdisplayskip}{3pt plus 0.5pt minus 2pt}
\setlength{\abovedisplayshortskip}{2pt}
\setlength{\belowdisplayshortskip}{3pt}
\begin{subequations}\label{eq:app-moments}
\begin{align}
 &c_{0}^{(1)}(L_Q)=-10,\qquad
 c_{2}^{(1)}(L_Q)=\frac{25}{3}L_Q+\frac{295}{36},\qquad
 c_{4}^{(1)}(L_Q)=\frac{182}{15}L_Q+\frac{10487}{450},\qquad
 c_{6}^{(1)}(L_Q)=\frac{1027}{70}L_Q+\frac{696217}{19600},\label{eq:app-one-loop}\\[4pt]
 &c_{0}^{(2)}(L_Q)=-L_Q\Bigl[\frac{35\zeta_2}{3}+\frac{8\zeta_3}{3}\Bigr]-\frac{1}{6}-\frac{329\zeta_2}{12}-\frac{65\zeta_3}{6}-\frac{9\zeta_4}{2},\label{eq:app-c0-2}\\
 &c_{2}^{(2)}(L_Q)=\frac{3275}{216}L_Q^2+L_Q\Bigl[\frac{125815}{1296}-\frac{215\zeta_2}{9}-\frac{8\zeta_3}{3}\Bigr]+\frac{1469575}{7776}-\frac{6151\zeta_2}{108}-\frac{1109\zeta_3}{18}-\frac{9\zeta_4}{2},\label{eq:app-c2-2}\\
 &c_{4}^{(2)}(L_Q)=\frac{69979}{2700}L_Q^2+L_Q\Bigl[\frac{14942851}{81000}-\frac{1309\zeta_2}{45}-\frac{8\zeta_3}{3}\Bigr]+\frac{93704273}{243000}-\frac{423983\zeta_2}{5400}-\frac{3866\zeta_3}{45}-\frac{9\zeta_4}{2},\label{eq:app-c4-2}\\
 &c_{6}^{(2)}(L_Q)=\frac{506311}{14700}L_Q^2+L_Q\Bigl[\frac{39004400063}{148176000}-\frac{1138\zeta_2}{35}-\frac{8\zeta_3}{3}\Bigr]+\frac{144163045556881}{248935680000}-\frac{11215051\zeta_2}{117600}-\frac{3576\zeta_3}{35}-\frac{9\zeta_4}{2},\label{eq:app-c6-2}\\[4pt]
 &c_{0}^{(3)}(L_Q)=-L_Q^2\Bigl[\frac{767\zeta_2}{36}+\frac{74\zeta_3}{9}+6\zeta_4\Bigr]-L_Q\Bigl[176\zeta_2+\frac{121\zeta_3}{6}+\frac{145\zeta_4}{12}+\frac{50\zeta_2\zeta_3}{9}-\frac{10\zeta_5}{3}\Bigr]\nonumber\\
 &\qquad{}+\frac{805}{24}-\frac{1175093\zeta_2}{2592}-\frac{64943\zeta_3}{864}-\frac{23077\zeta_4}{576}+\frac{20353\zeta_2\zeta_3}{216}+\frac{18127\zeta_5}{72}-\frac{301369\zeta_6}{2592}-\frac{115\zeta_3^2}{2},\label{eq:app-c0-3}\\[1pt]
 &c_{2}^{(3)}(L_Q)=\frac{173575}{5832}L_Q^3+L_Q^2\Bigl[\frac{116965}{324}-\frac{13189\zeta_2}{162}-\frac{572\zeta_3}{27}-6\zeta_4\Bigr]\nonumber\\
 &\qquad{}+L_Q\Bigl[\frac{850508839}{559872}-\frac{1079659\zeta_2}{1944}-\frac{184991\zeta_3}{648}-\frac{205\zeta_4}{12}-\frac{50\zeta_2\zeta_3}{9}+\frac{10\zeta_5}{3}\Bigr]\nonumber\\
 &\qquad{}+\frac{1755068987}{829440}-\frac{2308969319\zeta_2}{1119744}-\frac{1930624903\zeta_3}{933120}+\frac{26764891\zeta_4}{62208}+\frac{279143\zeta_2\zeta_3}{432}+\frac{82321\zeta_5}{16}-\frac{22709\zeta_6}{12}-\frac{7495\zeta_3^2}{6},\label{eq:app-c2-3}\\[1pt]
 &c_{4}^{(3)}(L_Q)=\frac{41077673}{729000}L_Q^3+L_Q^2\Bigl[\frac{884192729}{1215000}-\frac{959963\zeta_2}{8100}-\frac{3574\zeta_3}{135}-6\zeta_4\Bigr]\nonumber\\
 &\qquad{}+L_Q\Bigl[\frac{11505870002833}{3499200000}-\frac{103961131\zeta_2}{121500}-\frac{932917\zeta_3}{2025}-\frac{934\zeta_4}{45}-\frac{50\zeta_2\zeta_3}{9}+\frac{10\zeta_5}{3}\Bigr]+\frac{1226121969965671}{293932800000}\nonumber\\
 &\qquad{}-\frac{681976825507\zeta_2}{87480000}-\frac{489849164137\zeta_3}{40824000}+\frac{2382875483\zeta_4}{777600}+\frac{739571\zeta_2\zeta_3}{216}+\frac{11788739\zeta_5}{360}-\frac{2950961\zeta_6}{288}-\frac{40945\zeta_3^2}{6},\label{eq:app-c4-3}\\[1pt]
 &c_{6}^{(3)}(L_Q)=\frac{1476909187}{18522000}L_Q^3+L_Q^2\Bigl[\frac{2800741653833}{2593080000}-\frac{1294733\zeta_2}{8820}-\frac{9427\zeta_3}{315}-6\zeta_4\Bigr]+L_Q\Bigl[\frac{133978529155650019}{26138246400000}-\frac{61847468863\zeta_2}{55566000}\nonumber\\
 &\qquad{}-\frac{125676127\zeta_3}{211680}-\frac{29467\zeta_4}{1260}-\frac{50\zeta_2\zeta_3}{9}+\frac{10\zeta_5}{3}\Bigr]+\frac{167615593571021001517}{35129803161600000}-\frac{628241384345478499\zeta_2}{26885053440000}\nonumber\\
 &\qquad{}-\frac{906423117474359\zeta_3}{21337344000}+\frac{360522061919\zeta_4}{33868800}+\frac{70798925\zeta_2\zeta_3}{6048}+\frac{3491396057\zeta_5}{30240}-\frac{22044061\zeta_6}{648}-\frac{45325\zeta_3^2}{2}.\label{eq:app-c6-3}
\end{align}
\end{subequations}
\endgroup

\twocolumngrid
\bibliographystyle{apsrev4-2}
\bibliography{referencelib}

@article{Adler:1969gk,
  author  = {Adler, Stephen L.},
  title   = {Axial-Vector Vertex in Spinor Electrodynamics},
  journal = {Phys. Rev.},
  volume  = {177},
  pages   = {2426--2438},
  year    = {1969},
  doi     = {10.1103/PhysRev.177.2426}
}

@article{Bell:1969ts,
  author  = {Bell, J. S. and Jackiw, R.},
  title   = {A {PCAC} puzzle: {$\pi^0 \to \gamma\gamma$}
             in the {$\sigma$}-model},
  journal = {Nuovo Cim. A},
  volume  = {60},
  pages   = {47--61},
  year    = {1969},
  doi     = {10.1007/BF02823296}
}

@article{Lepage:1979zb,
  author  = {Lepage, G. Peter and Brodsky, Stanley J.},
  title   = {Exclusive processes in quantum chromodynamics: Evolution equations for hadronic wavefunctions and the form factors of mesons},
  journal = {Phys. Lett. B},
  volume  = {87},
  pages   = {359--365},
  year    = {1979},
  doi     = {10.1016/0370-2693(79)90554-9}
}

@article{Lepage:1980fj,
  author  = {Lepage, G. Peter and Brodsky, Stanley J.},
  title   = {Exclusive Processes in Perturbative Quantum Chromodynamics},
  journal = {Phys. Rev. D},
  volume  = {22},
  pages   = {2157--2198},
  year    = {1980},
  doi     = {10.1103/PhysRevD.22.2157}
}

@article{LepageBrodsky1979PRL,
  author  = {Lepage, G. Peter and Brodsky, Stanley J.},
  title   = {Exclusive Processes in Quantum Chromodynamics: The Form Factors of Baryons at Large Momentum Transfer},
  journal = {Phys. Rev. Lett.},
  volume  = {43},
  pages   = {545--549},
  year    = {1979},
  doi     = {10.1103/PhysRevLett.43.545},
  note    = {\href{https://doi.org/10.1103/PhysRevLett.43.1625}{Erratum, Phys. Rev. Lett. \textbf{43}, 1625 (1979)}}
}

@article{EfremovRadyushkin1980TMP,
  author  = {Efremov, A. V. and Radyushkin, A. V.},
  title   = {Asymptotic behavior of the pion form factor in quantum chromodynamics},
  journal = {Theor. Math. Phys.},
  volume  = {42},
  pages   = {97--110},
  year    = {1980},
  doi     = {10.1007/BF01032111}
}

@article{EfremovRadyushkin1980,
  author  = {Efremov, A. V. and Radyushkin, A. V.},
  title   = {Factorization and asymptotic behaviour of pion form factor in {QCD}},
  journal = {Phys. Lett. B},
  volume  = {94},
  pages   = {245--250},
  year    = {1980},
  doi     = {10.1016/0370-2693(80)90869-2}
}

@article{DuncanMueller1980PLB,
  author  = {Duncan, A. and Mueller, A. H.},
  title   = {Asymptotic behavior of exclusive and almost exclusive processes},
  journal = {Phys. Lett. B},
  volume  = {90},
  pages   = {159--163},
  year    = {1980},
  doi     = {10.1016/0370-2693(80)90074-X}
}

@article{DuncanMueller1980PRD,
  author  = {Duncan, A. and Mueller, A. H.},
  title   = {Asymptotic behavior of composite-particle form factors and the renormalization group},
  journal = {Phys. Rev. D},
  volume  = {21},
  pages   = {1636--1650},
  year    = {1980},
  doi     = {10.1103/PhysRevD.21.1636}
}

@article{ChernyakZhitnitsky1984,
  author  = {Chernyak, V. L. and Zhitnitsky, A. R.},
  title   = {Asymptotic behaviour of exclusive processes in {QCD}},
  journal = {Phys. Rep.},
  volume  = {112},
  pages   = {173--318},
  year    = {1984},
  doi     = {10.1016/0370-1573(84)90126-1}
}

@article{CELLO:1991TFF,
  author        = {Behrend, H.-J. and others},
  collaboration = {CELLO Collaboration},
  title         = {A Measurement of the $\pi^0$, $\eta$ and $\eta'$ Electromagnetic Form Factors},
  journal       = {Z. Phys. C},
  volume        = {49},
  pages         = {401--410},
  year          = {1991},
  doi           = {10.1007/BF01549692}
}

@article{CLEO:1998TFF,
  author        = {Gronberg, J. and others},
  collaboration = {CLEO Collaboration},
  title         = {Measurements of the Meson-Photon Transition Form Factors of Light Pseudoscalar Mesons at Large Momentum Transfer},
  journal       = {Phys. Rev. D},
  volume        = {57},
  pages         = {33--54},
  year          = {1998},
  doi           = {10.1103/PhysRevD.57.33},
  eprint        = {hep-ex/9707031},
  archivePrefix = {arXiv}
}

@article{BaBar:2009mc,
  author        = {Aubert, Bernard and others},
  collaboration = {BABAR Collaboration},
  title         = {Measurement of the $\gamma\gamma^*\to\pi^0$ Transition
                   Form Factor},
  journal       = {Phys. Rev. D},
  volume        = {80},
  pages         = {052002},
  year          = {2009},
  doi           = {10.1103/PhysRevD.80.052002},
  eprint        = {0905.4778},
  archivePrefix = {arXiv},
  primaryClass  = {hep-ex}
}

@article{Belle:2012wwz,
  author        = {Uehara, S. and others},
  collaboration = {Belle Collaboration},
  title         = {Measurement of $\gamma\gamma^*\to\pi^0$ Transition Form
                   Factor at {Belle}},
  journal       = {Phys. Rev. D},
  volume        = {86},
  pages         = {092007},
  year          = {2012},
  doi           = {10.1103/PhysRevD.86.092007},
  eprint        = {1205.3249},
  archivePrefix = {arXiv},
  primaryClass  = {hep-ex}
}

@misc{BESIII:2025PionTFF,
  author        = {Ablikim, M. and others},
  collaboration = {BESIII Collaboration},
  title         = {Measurement of the space-like {$\pi^0$} transition form factor},
  year          = {2025},
  eprint        = {2509.07685},
  archivePrefix = {arXiv},
  primaryClass  = {hep-ex}
}

@article{Feng:2012ck,
  author        = {Feng, Xu and Aoki, Sinya and Fukaya, Hidenori and Hashimoto, Shoji and
                   Kaneko, Takashi and Noaki, Jun-ichi and Shintani, Eigo},
  collaboration = {JLQCD Collaboration},
  title         = {Two-photon decay of the neutral pion in lattice {QCD}},
  journal       = {Phys. Rev. Lett.},
  volume        = {109},
  pages         = {182001},
  year          = {2012},
  doi           = {10.1103/PhysRevLett.109.182001},
  eprint        = {1206.1375},
  archivePrefix = {arXiv},
  primaryClass  = {hep-lat}
}

@article{Gerardin:2019vio,
  author        = {G{\'e}rardin, Antoine and Meyer, Harvey B. and Nyffeler, Andreas},
  title         = {Lattice calculation of the pion transition form factor with {$N_f=2+1$} {Wilson} quarks},
  journal       = {Phys. Rev. D},
  volume        = {100},
  pages         = {034520},
  year          = {2019},
  doi           = {10.1103/PhysRevD.100.034520},
  eprint        = {1903.09471},
  archivePrefix = {arXiv},
  primaryClass  = {hep-lat}
}

@article{Alexandrou:2023PionTFF,
  author        = {Alexandrou, C. and others},
  collaboration = {Extended Twisted Mass Collaboration},
  title         = {Pion transition form factor from twisted-mass lattice {QCD} and the hadronic light-by-light {$\pi^0$}-pole contribution to the muon {$g-2$}},
  journal       = {Phys. Rev. D},
  volume        = {108},
  pages         = {094514},
  year          = {2023},
  doi           = {10.1103/PhysRevD.108.094514},
  eprint        = {2308.12458},
  archivePrefix = {arXiv},
  primaryClass  = {hep-lat}
}

@article{Gerardin:2025PseudoscalarTFF,
  author        = {G{\'e}rardin, Antoine and Verplanke, Willem E. A. and Wang, Gen and Fodor, Zoltan and
                   Guenther, Jana N. and Lellouch, Laurent and Szabo, Kalman K. and Varnhorst, Lukas},
  title         = {Lattice calculation of the {$\pi^0$}, {$\eta$} and {$\eta^\prime$} transition form factors and the hadronic light-by-light contribution to the muon {$g-2$}},
  journal       = {Phys. Rev. D},
  volume        = {111},
  pages         = {054511},
  year          = {2025},
  doi           = {10.1103/PhysRevD.111.054511},
  eprint        = {2305.04570},
  archivePrefix = {arXiv},
  primaryClass  = {hep-lat}
}

@article{Lin:2025PionPole,
  author        = {Lin, Tian and Bruno, Mattia and Feng, Xu and Jin, Lu-Chang and Lehner, Christoph and
                   Liu, Chuan and Luo, Qi-Yuan},
  title         = {Lattice {QCD} calculation of the {$\pi^0$}-pole contribution to the hadronic light-by-light scattering in the anomalous magnetic moment of the muon},
  journal       = {Rep. Prog. Phys.},
  volume        = {88},
  pages         = {080501},
  year          = {2025},
  doi           = {10.1088/1361-6633/adf147},
  eprint        = {2411.06349},
  archivePrefix = {arXiv},
  primaryClass  = {hep-lat}
}

@article{Aoyama:2020ynm,
  author        = {Aoyama, T. and others},
  title         = {The anomalous magnetic moment of the muon
                   in the Standard Model},
  journal       = {Phys. Rep.},
  volume        = {887},
  pages         = {1--166},
  year          = {2020},
  doi           = {10.1016/j.physrep.2020.07.006},
  eprint        = {2006.04822},
  archivePrefix = {arXiv},
  primaryClass  = {hep-ph}
}

@article{Hoferichter:2018dispersive,
  author        = {Hoferichter, Martin and Hoid, Bai-Long and Kubis, Bastian and
                   Leupold, Stefan and Schneider, Sebastian P.},
  title         = {Dispersion Relation for Hadronic Light-by-Light Scattering:
                   Pion Pole},
  journal       = {J. High Energy Phys.},
  volume        = {10},
  pages         = {141},
  year          = {2018},
  doi           = {10.1007/JHEP10(2018)141},
  eprint        = {1808.04823},
  archivePrefix = {arXiv},
  primaryClass  = {hep-ph}
}

@article{Wang:2017PionPhoton,
  author        = {Wang, Yu-Ming and Shen, Yue-Long},
  title         = {Subleading power corrections to the pion-photon
                   transition form factor in {QCD}},
  journal       = {J. High Energy Phys.},
  volume        = {12},
  pages         = {037},
  year          = {2017},
  doi           = {10.1007/JHEP12(2017)037},
  eprint        = {1706.05680},
  archivePrefix = {arXiv},
  primaryClass  = {hep-ph}
}

@article{Shen:2019PhotonHigherTwist,
  author        = {Shen, Yue-Long and Gao, Jing and L{\"u}, Cai-Dian and Miao, Yan},
  title         = {Power corrections to the pion transition form factor from higher-twist distribution amplitudes of a photon},
  journal       = {Phys. Rev. D},
  volume        = {99},
  pages         = {096013},
  year          = {2019},
  doi           = {10.1103/PhysRevD.99.096013},
  eprint        = {1901.10259},
  archivePrefix = {arXiv},
  primaryClass  = {hep-ph}
}

@article{Nandi:2007KT,
  author        = {Nandi, Soumitra and Li, Hsiang-nan},
  title         = {Next-to-leading-order corrections to exclusive processes in {$k_T$} factorization},
  journal       = {Phys. Rev. D},
  volume        = {76},
  pages         = {034008},
  year          = {2007},
  doi           = {10.1103/PhysRevD.76.034008},
  eprint        = {0704.3790},
  archivePrefix = {arXiv},
  primaryClass  = {hep-ph}
}

@article{Li:2009PionKT,
  author        = {Li, Hsiang-nan and Mishima, Satoshi},
  title         = {Pion transition form factor in {$k_T$} factorization},
  journal       = {Phys. Rev. D},
  volume        = {80},
  pages         = {074024},
  year          = {2009},
  doi           = {10.1103/PhysRevD.80.074024},
  eprint        = {0907.0166},
  archivePrefix = {arXiv},
  primaryClass  = {hep-ph}
}

@article{Li:2014JointResummation,
  author        = {Li, Hsiang-nan and Shen, Yue-Long and Wang, Yu-Ming},
  title         = {Joint resummation for pion wave function and pion
                   transition form factor},
  journal       = {J. High Energy Phys.},
  volume        = {01},
  pages         = {004},
  year          = {2014},
  doi           = {10.1007/JHEP01(2014)004},
  eprint        = {1310.3672},
  archivePrefix = {arXiv},
  primaryClass  = {hep-ph}
}

@article{Chai:2025MesonFormFactors,
  author        = {Chai, Jian and Cheng, Shan},
  title         = {Form factors of light pseudoscalar mesons from the
                   perturbative {QCD} approach},
  journal       = {J. High Energy Phys.},
  volume        = {06},
  pages         = {229},
  year          = {2025},
  doi           = {10.1007/JHEP06(2025)229},
  eprint        = {2501.08783},
  archivePrefix = {arXiv},
  primaryClass  = {hep-ph}
}

@article{delAguila:1981nk,
  author  = {del Aguila, F. and Chase, M. K.},
  title   = {Higher Order {QCD} Corrections to an Exclusive Two-Photon
             Process},
  journal = {Nucl. Phys. B},
  volume  = {193},
  number  = {2},
  pages   = {517--528},
  year    = {1981},
  doi     = {10.1016/0550-3213(81)90344-8}
}

@article{Braaten:1982yp,
  author  = {Braaten, Eric},
  title   = {Quantum-Chromodynamic Corrections to Meson-Photon Transition
             Form Factors},
  journal = {Phys. Rev. D},
  volume  = {28},
  pages   = {524--533},
  year    = {1983},
  doi     = {10.1103/PhysRevD.28.524}
}

@article{Kadantseva:1985kb,
  author  = {Kadantseva, E. P. and Mikhailov, S. V. and Radyushkin, A. V.},
  title   = {Total $\alpha_s$ Corrections to Processes
             $\gamma^*\gamma^*\to\pi^0$ and $\gamma^*\pi\to\pi$ in
             a Perturbative {QCD}},
  journal = {Sov. J. Nucl. Phys.},
  volume  = {44},
  pages   = {326},
  year    = {1986},
  note    = {[Yad. Fiz. \textbf{44}, 507 (1986)]}
}

@article{Braun:2021grd,
  author        = {Braun, V. M. and Manashov, A. N. and Moch, S. and
                   Sch{\"o}nleber, J.},
  title         = {Axial-Vector Contributions in Two-Photon Reactions:
                   Pion Transition Form Factor and Deeply-Virtual Compton
                   Scattering at {NNLO} in {QCD}},
  journal       = {Phys. Rev. D},
  volume        = {104},
  pages         = {094007},
  year          = {2021},
  doi           = {10.1103/PhysRevD.104.094007},
  eprint        = {2106.01437},
  archivePrefix = {arXiv},
  primaryClass  = {hep-ph}
}

@article{Gao:2021iqq,
  author        = {Gao, J. and Huber, T. and Ji, Y. and Wang, Y.-M.},
  title         = {Next-to-Next-to-Leading-Order {QCD} Prediction for the
                   Photon-Pion Form Factor},
  journal       = {Phys. Rev. Lett.},
  volume        = {128},
  pages         = {062003},
  year          = {2022},
  doi           = {10.1103/PhysRevLett.128.062003},
  eprint        = {2106.01390},
  archivePrefix = {arXiv},
  primaryClass  = {hep-ph}
}

@article{Melic:2002ij,
  author        = {Meli{\'c}, B. and M{\"u}ller, D. and
                   Passek-Kumeri{\v c}ki, K.},
  title         = {Next-to-Next-to-Leading Order Prediction for the
                   Photon-to-Pion Transition Form Factor},
  journal       = {Phys. Rev. D},
  volume        = {68},
  pages         = {014013},
  year          = {2003},
  doi           = {10.1103/PhysRevD.68.014013},
  eprint        = {hep-ph/0212346},
  archivePrefix = {arXiv}
}

@article{KraenklManashov2011,
  author        = {Kr{\"a}nkl, Susanne and Manashov, Alexander},
  title         = {Two-Loop Renormalization of Three-Quark Operators in {QCD}},
  journal       = {Phys. Lett. B},
  volume        = {703},
  number        = {4},
  pages         = {519--523},
  year          = {2011},
  doi           = {10.1016/j.physletb.2011.08.028},
  eprint        = {1107.3718},
  archivePrefix = {arXiv},
  primaryClass  = {hep-ph}
}

@article{Duhr:2019PolyLogTools,
  author        = {Duhr, Claude and Dulat, Falko},
  title         = {{PolyLogTools} -- Polylogs for the Masses},
  journal       = {J. High Energy Phys.},
  volume        = {08},
  pages         = {135},
  year          = {2019},
  doi           = {10.1007/JHEP08(2019)135},
  eprint        = {1904.07279},
  archivePrefix = {arXiv},
  primaryClass  = {hep-th}
}

@article{Bali:2019RQCD,
  author        = {Bali, Gunnar S. and others},
  collaboration = {RQCD Collaboration},
  title         = {Light-cone distribution amplitudes of pseudoscalar mesons from lattice {QCD}},
  journal       = {J. High Energy Phys.},
  volume        = {08},
  pages         = {065},
  year          = {2019},
  doi           = {10.1007/JHEP08(2019)065},
  eprint        = {1903.08038},
  archivePrefix = {arXiv},
  primaryClass  = {hep-lat},
  note          = {\href{https://doi.org/10.1007/JHEP11(2020)037}{Addendum, J. High Energy Phys. \textbf{11} (2020) 037}}
}

@article{Braun:2017cih,
  author        = {Braun, V. M. and Manashov, A. N. and Moch, S. and
                   Strohmaier, M.},
  title         = {Three-Loop Evolution Equation for Flavor-Nonsinglet
                   Operators in Off-Forward Kinematics},
  journal       = {J. High Energy Phys.},
  volume        = {06},
  pages         = {037},
  year          = {2017},
  doi           = {10.1007/JHEP06(2017)037},
  eprint        = {1703.09532},
  archivePrefix = {arXiv},
  primaryClass  = {hep-ph}
}

@article{Bakulev:2012sm,
  author        = {Bakulev, Alexander P. and Khandramai, Vyacheslav L.},
  title         = {{FAPT}: A {Mathematica} Package for Calculations in
                   {QCD} Fractional Analytic Perturbation Theory},
  journal       = {Comput. Phys. Commun.},
  volume        = {184},
  pages         = {183--193},
  year          = {2013},
  doi           = {10.1016/j.cpc.2012.08.014},
  eprint        = {1204.2679},
  archivePrefix = {arXiv},
  primaryClass  = {hep-ph}
}

@misc{Shi:2026DoubleVirtual,
  author        = {Shi, Bo-Xuan},
  title         = {Next-to-next-to-leading-order {QCD} prediction for the doubly virtual pion transition form factor},
  year          = {2026},
  eprint        = {2612.00505},
  archivePrefix = {arXiv},
  primaryClass  = {hep-ph}
}

@article{DittesRadyushkin1984,
  author  = {Dittes, F.-M. and Radyushkin, A. V.},
  title   = {Two-loop contribution to the evolution of the pion wave function},
  journal = {Phys. Lett. B},
  volume  = {134},
  pages   = {359--362},
  doi     = {10.1016/0370-2693(84)90016-9},
  year    = {1984}
}

@article{Sarmadi1984,
  author  = {Sarmadi, M. H.},
  title   = {The pion evolution kernel beyond the leading order},
  journal = {Phys. Lett. B},
  volume  = {143},
  pages   = {471--475},
  doi     = {10.1016/0370-2693(84)91504-1},
  year    = {1984}
}

@article{MikhailovRadyushkin1985,
  author  = {Mikhailov, S. V. and Radyushkin, A. V.},
  title   = {Evolution kernels in {QCD}: Two-loop calculation in {Feynman} gauge},
  journal = {Nucl. Phys. B},
  volume  = {254},
  pages   = {89--126},
  doi     = {10.1016/0550-3213(85)90213-5},
  year    = {1985}
}

@misc{Chen:2026ThreeLoopEvolution,
  author        = {Chen, Long-Bin and Ji, Yao and Shi, Bo-Xuan
                   and Wang, Yu-Ming},
  title         = {Three-Loop {QCD} Evolution for Nonforward
                   Hadron Distribution Amplitudes},
  year          = {2026},
  eprint        = {2611.38840},
  archivePrefix = {arXiv},
  primaryClass  = {hep-ph}
}

@misc{Chen:2026DoubleVirtual,
  author        = {Chen, Wen and Feng, Feng and Jia, Yu and Tang, Guang},
  title         = {Next-to-next-to-leading-order {QCD} Calculation of the
                   {$\gamma^*\gamma^*\to\pi^0$} transition form factor},
  year          = {2026},
  eprint        = {2612.04216},
  archivePrefix = {arXiv},
  primaryClass  = {hep-ph}
}

@article{Schoenleber:2022Threshold,
  author        = {Schoenleber, Jakob},
  title         = {Resummation of threshold logarithms in deeply-virtual
                   {Compton} scattering},
  journal       = {J. High Energy Phys.},
  volume        = {02},
  pages         = {207},
  year          = {2023},
  doi           = {10.1007/JHEP02(2023)207},
  eprint        = {2209.09015},
  archivePrefix = {arXiv},
  primaryClass  = {hep-ph}
}

@article{Schoenleber:2024dvq,
  author        = {Schoenleber, Jakob},
  title         = {Threshold resummation for double-deeply virtual {Compton} scattering},
  journal       = {J. High Energy Phys.},
  volume        = {01},
  pages         = {142},
  year          = {2025},
  doi           = {10.1007/JHEP01(2025)142},
  eprint        = {2411.11686},
  archivePrefix = {arXiv},
  primaryClass  = {hep-ph}
}

@article{Gehrmann:2010ue,
  author        = {Gehrmann, T. and Glover, E. W. N. and Huber, T. and
                   Ikizlerli, N. and Studerus, C.},
  title         = {Calculation of the quark and gluon form factors to
                   three loops in {QCD}},
  journal       = {J. High Energy Phys.},
  volume        = {06},
  pages         = {094},
  year          = {2010},
  doi           = {10.1007/JHEP06(2010)094},
  eprint        = {1004.3653},
  archivePrefix = {arXiv},
  primaryClass  = {hep-ph}
}

@article{Liu:2020ydl,
  author        = {Liu, Ze Long and Neubert, Matthias},
  title         = {Two-Loop Radiative Jet Function for Exclusive
                   {$B$}-Meson and {Higgs} Decays},
  journal       = {J. High Energy Phys.},
  volume        = {06},
  pages         = {060},
  year          = {2020},
  doi           = {10.1007/JHEP06(2020)060},
  eprint        = {2003.03393},
  archivePrefix = {arXiv},
  primaryClass  = {hep-ph}
}

@misc{Liu:2026ajj,
  author        = {Liu, Ze Long and Tang, Guang and Wang, Zhe-Yu},
  title         = {{RG} evolution of the {$B$}-meson {LCDA} and radiative
                   jet function at three loops},
  year          = {2026},
  eprint        = {2611.18206},
  archivePrefix = {arXiv},
  primaryClass  = {hep-ph}
}

@misc{Huang:2026fck,
  author        = {Huang, Yong-Kang and Ji, Yao and Shi, Bo-Xuan and Wang, Xing
                   and Wang, Yu-Ming and Wei, Yu-Xiang},
  title         = {Next-to-Next-to-Next-to-Leading-Order Prediction for the
                   Radiative {$B_u^- \to \gamma\ell^-\bar\nu_\ell$} Decay},
  year          = {2026},
  eprint        = {2611.18202},
  archivePrefix = {arXiv},
  primaryClass  = {hep-ph}
}

@article{Nogueira:1993QGRAF,
  author  = {Nogueira, Paulo},
  title   = {Automatic {Feynman} Graph Generation},
  journal = {J. Comput. Phys.},
  volume  = {105},
  number  = {2},
  pages   = {279--289},
  year    = {1993},
  doi     = {10.1006/jcph.1993.1074}
}

@article{Feng:2021kha,
  author        = {Feng, Feng and Xie, Yi-Fan and Zhou, Qiu-Chen and Tang, Shan-Rong},
  title         = {{HepLib}: A {C++} Library for High Energy Physics},
  journal       = {Comput. Phys. Commun.},
  volume        = {265},
  pages         = {107982},
  year          = {2021},
  doi           = {10.1016/j.cpc.2021.107982},
  eprint        = {2103.08507},
  archivePrefix = {arXiv},
  primaryClass  = {hep-ph}
}

@article{Feng:2012iq,
  author        = {Feng, Feng},
  title         = {{Apart}: A Generalized {Mathematica} Apart Function},
  journal       = {Comput. Phys. Commun.},
  volume        = {183},
  pages         = {2158--2164},
  year          = {2012},
  doi           = {10.1016/j.cpc.2012.03.025},
  eprint        = {1204.2314},
  archivePrefix = {arXiv},
  primaryClass  = {hep-ph}
}

@article{Chetyrkin:1981qh,
  author  = {Chetyrkin, K. G. and Tkachov, F. V.},
  title   = {Integration by Parts: The Algorithm to Calculate {$\beta$}-Functions in 4 Loops},
  journal = {Nucl. Phys. B},
  volume  = {192},
  pages   = {159--204},
  year    = {1981},
  doi     = {10.1016/0550-3213(81)90199-1}
}

@article{Tkachov:1981wb,
  author  = {Tkachov, F. V.},
  title   = {A Theorem on Analytical Calculability of 4-Loop Renormalization Group Functions},
  journal = {Phys. Lett. B},
  volume  = {100},
  pages   = {65--68},
  year    = {1981},
  doi     = {10.1016/0370-2693(81)90288-4}
}

@article{Lange:2025Kira3,
  author        = {Lange, Fabian and Usovitsch, Johann and Wu, Zihao},
  title         = {{Kira 3}: integral reduction with efficient seeding and optimized equation selection},
  journal       = {Comput. Phys. Commun.},
  volume        = {322},
  pages         = {109999},
  year          = {2026},
  doi           = {10.1016/j.cpc.2025.109999},
  eprint        = {2505.20197},
  archivePrefix = {arXiv},
  primaryClass  = {hep-ph}
}

@article{Klappert:2019emp,
  author        = {Klappert, Jonas and Lange, Fabian},
  title         = {Reconstructing Rational Functions with {FireFly}},
  journal       = {Comput. Phys. Commun.},
  volume        = {247},
  pages         = {106951},
  year          = {2020},
  doi           = {10.1016/j.cpc.2019.106951},
  eprint        = {1904.00009},
  archivePrefix = {arXiv},
  primaryClass  = {cs.SC}
}

@article{Henn:2013pwa,
  author        = {Henn, Johannes M.},
  title         = {Multiloop Integrals in Dimensional Regularization Made Simple},
  journal       = {Phys. Rev. Lett.},
  volume        = {110},
  pages         = {251601},
  year          = {2013},
  doi           = {10.1103/PhysRevLett.110.251601},
  eprint        = {1304.1806},
  archivePrefix = {arXiv},
  primaryClass  = {hep-th}
}

@article{Kotikov:1990kg,
  author  = {Kotikov, A. V.},
  title   = {Differential Equations Method: New Technique for Massive
             {Feynman} Diagrams Calculation},
  journal = {Phys. Lett. B},
  volume  = {254},
  pages   = {158--164},
  year    = {1991},
  doi     = {10.1016/0370-2693(91)90413-K}
}

@article{Remiddi:1997ny,
  author        = {Remiddi, Ettore},
  title         = {Differential Equations for {Feynman} Graph Amplitudes},
  journal       = {Nuovo Cim. A},
  volume        = {110},
  pages         = {1435--1452},
  year          = {1997},
  doi           = {10.1007/BF03185566},
  eprint        = {hep-th/9711188},
  archivePrefix = {arXiv}
}

@article{Gehrmann:1999as,
  author        = {Gehrmann, T. and Remiddi, E.},
  title         = {Differential Equations for Two-Loop Four-Point Functions},
  journal       = {Nucl. Phys. B},
  volume        = {580},
  pages         = {485--518},
  year          = {2000},
  doi           = {10.1016/S0550-3213(00)00223-6},
  eprint        = {hep-ph/9912329},
  archivePrefix = {arXiv}
}

@article{Chen:2025AmpRed,
  author        = {Chen, Wen},
  title         = {Semi-Automatic Calculations of Multi-Loop {Feynman}
                   Amplitudes with {AmpRed}},
  journal       = {Comput. Phys. Commun.},
  volume        = {312},
  pages         = {109607},
  year          = {2025},
  doi           = {10.1016/j.cpc.2025.109607},
  eprint        = {2408.06426},
  archivePrefix = {arXiv},
  primaryClass  = {hep-ph}
}

@misc{Chen:2025AmpRedContinuation,
  author        = {Chen, Wen},
  title         = {An Improvement of {AmpRed}: Analytic Continuation
                   of Complex Integrals},
  year          = {2025},
  eprint        = {2505.13540},
  archivePrefix = {arXiv},
  primaryClass  = {hep-ph}
}

@article{Liu:2022chg,
  author        = {Liu, Xiao and Ma, Yan-Qing},
  title         = {{AMFlow}: A {Mathematica} Package for {Feynman} Integrals
                   Computation via Auxiliary Mass Flow},
  journal       = {Comput. Phys. Commun.},
  volume        = {283},
  pages         = {108565},
  year          = {2023},
  doi           = {10.1016/j.cpc.2022.108565},
  eprint        = {2201.11669},
  archivePrefix = {arXiv},
  primaryClass  = {hep-ph}
}

@misc{Wang:2026LPC,
  author        = {Wang, Ji-Hao and Cai, Mengchu and Hua, Jun and Ji, Xiangdong
                   and Liang, Jian and Sch{\"a}fer, Andreas and Wang, Wei and
                   Yang, Yi-Bo and Zhang, Jian-Hui and Zhang, Qi-An},
  collaboration = {Lattice Parton Collaboration},
  title         = {Precise Determination of Pion and Kaon Distribution
                   Amplitudes from Lattice {QCD}},
  year          = {2026},
  eprint        = {2612.31533},
  archivePrefix = {arXiv},
  primaryClass  = {hep-lat}
}

@article{Mueller:1998fv,
  author        = {M{\"u}ller, D. and Robaschik, D. and Geyer, B. and
                   Dittes, F.-M. and Ho{\v{r}}ej{\v{s}}{\'{\i}}, J.},
  title         = {Wave functions, evolution equations and evolution kernels
                   from light-ray operators of {QCD}},
  journal       = {Fortsch. Phys.},
  volume        = {42},
  pages         = {101--141},
  year          = {1994},
  doi           = {10.1002/prop.2190420202},
  eprint        = {hep-ph/9812448},
  archivePrefix = {arXiv}
}

@article{Ji:1996ek,
  author        = {Ji, Xiang-Dong},
  title         = {Gauge-Invariant Decomposition of Nucleon Spin},
  journal       = {Phys. Rev. Lett.},
  volume        = {78},
  pages         = {610--613},
  year          = {1997},
  doi           = {10.1103/PhysRevLett.78.610},
  eprint        = {hep-ph/9603249},
  archivePrefix = {arXiv}
}

@article{Ji:1996nm,
  author        = {Ji, Xiang-Dong},
  title         = {Deeply virtual {Compton} scattering},
  journal       = {Phys. Rev. D},
  volume        = {55},
  pages         = {7114--7125},
  year          = {1997},
  doi           = {10.1103/PhysRevD.55.7114},
  eprint        = {hep-ph/9609381},
  archivePrefix = {arXiv}
}

@article{Radyushkin:1996nd,
  author        = {Radyushkin, A. V.},
  title         = {Scaling limit of deeply virtual {Compton} scattering},
  journal       = {Phys. Lett. B},
  volume        = {380},
  pages         = {417--425},
  year          = {1996},
  doi           = {10.1016/0370-2693(96)00528-X},
  eprint        = {hep-ph/9604317},
  archivePrefix = {arXiv}
}

@article{Radyushkin:1997ki,
  author        = {Radyushkin, A. V.},
  title         = {Nonforward parton distributions},
  journal       = {Phys. Rev. D},
  volume        = {56},
  pages         = {5524--5557},
  year          = {1997},
  doi           = {10.1103/PhysRevD.56.5524},
  eprint        = {hep-ph/9704207},
  archivePrefix = {arXiv}
}

@article{Diehl:2003ny,
  author        = {Diehl, Markus},
  title         = {Generalized parton distributions},
  journal       = {Phys. Rep.},
  volume        = {388},
  pages         = {41--277},
  year          = {2003},
  doi           = {10.1016/j.physrep.2003.08.002},
  eprint        = {hep-ph/0307382},
  archivePrefix = {arXiv}
}

@article{Belitsky:2005qn,
  author        = {Belitsky, A. V. and Radyushkin, A. V.},
  title         = {Unraveling hadron structure with generalized parton distributions},
  journal       = {Phys. Rep.},
  volume        = {418},
  pages         = {1--387},
  year          = {2005},
  doi           = {10.1016/j.physrep.2005.06.002},
  eprint        = {hep-ph/0504030},
  archivePrefix = {arXiv}
}

@misc{Guo:2026GPDReview,
  author        = {Guo, Yuxun and Ji, Xiangdong and Ji, Yao and Zhang, Jialu},
  title         = {Generalized parton distributions: Theory meets experiment},
  year          = {2026},
  eprint        = {2609.19544},
  archivePrefix = {arXiv},
  primaryClass  = {hep-ph}
}

@article{ZEUS:2003pdi,
  author        = {Chekanov, S. and others},
  collaboration = {ZEUS Collaboration},
  title         = {Measurement of deeply virtual {Compton} scattering at {HERA}},
  journal       = {Phys. Lett. B},
  volume        = {573},
  pages         = {46--62},
  year          = {2003},
  doi           = {10.1016/j.physletb.2003.08.003},
  eprint        = {hep-ex/0305028},
  archivePrefix = {arXiv}
}

@article{HERMES:2001bob,
  author        = {Airapetian, A. and others},
  collaboration = {HERMES Collaboration},
  title         = {Measurement of the beam spin azimuthal asymmetry associated with deeply virtual {Compton} scattering},
  journal       = {Phys. Rev. Lett.},
  volume        = {87},
  pages         = {182001},
  year          = {2001},
  doi           = {10.1103/PhysRevLett.87.182001},
  eprint        = {hep-ex/0106068},
  archivePrefix = {arXiv}
}

@article{COMPASS:2018pup,
  author        = {Akhunzyanov, R. and others},
  collaboration = {COMPASS Collaboration},
  title         = {Transverse extension of partons in the proton probed in the sea-quark range by measuring the {DVCS} cross section},
  journal       = {Phys. Lett. B},
  volume        = {793},
  pages         = {188--194},
  year          = {2019},
  doi           = {10.1016/j.physletb.2019.04.038},
  note          = {\href{https://doi.org/10.1016/j.physletb.2019.135129}{Corrigendum, Phys. Lett. B \textbf{800}, 135129 (2020)}},
  eprint        = {1802.02739},
  archivePrefix = {arXiv},
  primaryClass  = {hep-ex}
}

@article{MunozCamacho:2006hx,
  author        = {Mu{\~n}oz Camacho, C. and others},
  collaboration = {Jefferson Lab Hall A Collaboration},
  title         = {Scaling Tests of the Cross Section for Deeply Virtual {Compton} Scattering},
  journal       = {Phys. Rev. Lett.},
  volume        = {97},
  pages         = {262002},
  year          = {2006},
  doi           = {10.1103/PhysRevLett.97.262002},
  eprint        = {nucl-ex/0607029},
  archivePrefix = {arXiv}
}

@article{Benali:2020HallA,
  author        = {Benali, M. and others},
  collaboration = {Jefferson Lab Hall A Collaboration},
  title         = {Deeply virtual {Compton} scattering off the neutron},
  journal       = {Nature Phys.},
  volume        = {16},
  pages         = {191--198},
  year          = {2020},
  doi           = {10.1038/s41567-019-0774-3},
  eprint        = {2109.02076},
  archivePrefix = {arXiv},
  primaryClass  = {hep-ph}
}

@article{Georges:2022icq,
  author        = {Georges, F. and others},
  collaboration = {Jefferson Lab Hall A Collaboration},
  title         = {Deeply Virtual {Compton} Scattering Cross Section at High {Bjorken} {$x_B$}},
  journal       = {Phys. Rev. Lett.},
  volume        = {128},
  pages         = {252002},
  year          = {2022},
  doi           = {10.1103/PhysRevLett.128.252002},
  eprint        = {2201.03714},
  archivePrefix = {arXiv},
  primaryClass  = {hep-ph}
}

@article{CLAS:2001wjj,
  author        = {Stepanyan, S. and others},
  collaboration = {CLAS Collaboration},
  title         = {First Observation of Exclusive Deeply Virtual {Compton} Scattering in Polarized Beam Asymmetry Measurements},
  journal       = {Phys. Rev. Lett.},
  volume        = {87},
  pages         = {182002},
  year          = {2001},
  doi           = {10.1103/PhysRevLett.87.182002},
  eprint        = {hep-ex/0107043},
  archivePrefix = {arXiv}
}

@article{Christiaens:2022jvv,
  author        = {Christiaens, G. and others},
  collaboration = {CLAS Collaboration},
  title         = {First {CLAS12} Measurement of Deeply Virtual {Compton} Scattering Beam-Spin Asymmetries in the Extended Valence Region},
  journal       = {Phys. Rev. Lett.},
  volume        = {130},
  pages         = {211902},
  year          = {2023},
  doi           = {10.1103/PhysRevLett.130.211902},
  eprint        = {2211.11274},
  archivePrefix = {arXiv},
  primaryClass  = {hep-ex}
}

@article{dHose:2016mda,
  author  = {d'Hose, Nicole and Niccolai, Silvia and Rostomyan, Armine},
  title   = {Experimental overview of Deeply Virtual {Compton} Scattering},
  journal = {Eur. Phys. J. A},
  volume  = {52},
  pages   = {151},
  year    = {2016},
  doi     = {10.1140/epja/i2016-16151-9}
}

@article{AbdulKhalek:2021gbh,
  author        = {Abdul Khalek, R. and others},
  title         = {Science Requirements and Detector Concepts for the Electron-Ion Collider: {EIC} Yellow Report},
  journal       = {Nucl. Phys. A},
  volume        = {1026},
  pages         = {122447},
  year          = {2022},
  doi           = {10.1016/j.nuclphysa.2022.122447},
  eprint        = {2103.05419},
  archivePrefix = {arXiv},
  primaryClass  = {physics.ins-det}
}

@article{Anderle:2021wcy,
  author        = {Anderle, Daniele P. and others},
  title         = {Electron-ion collider in {China}},
  journal       = {Front. Phys. (Beijing)},
  volume        = {16},
  pages         = {64701},
  year          = {2021},
  doi           = {10.1007/s11467-021-1062-0},
  eprint        = {2102.09222},
  archivePrefix = {arXiv},
  primaryClass  = {nucl-ex}
}

@article{Goloskokov:2009ia,
  author        = {Goloskokov, S. V. and Kroll, P.},
  title         = {An attempt to understand exclusive {$\pi^+$} electroproduction},
  journal       = {Eur. Phys. J. C},
  volume        = {65},
  pages         = {137--151},
  year          = {2010},
  doi           = {10.1140/epjc/s10052-009-1178-9},
  eprint        = {0906.0460},
  archivePrefix = {arXiv},
  primaryClass  = {hep-ph}
}

@article{Goloskokov:2011rd,
  author        = {Goloskokov, S. V. and Kroll, P.},
  title         = {Transversity in hard exclusive electroproduction of pseudoscalar mesons},
  journal       = {Eur. Phys. J. A},
  volume        = {47},
  pages         = {112},
  year          = {2011},
  doi           = {10.1140/epja/i2011-11112-6},
  eprint        = {1106.4897},
  archivePrefix = {arXiv},
  primaryClass  = {hep-ph}
}

@article{Guo:2025GUMP,
  author        = {Guo, Yuxun and Aslan, Fatma P. and Ji, Xiangdong and
                   Santiago, M. Gabriel},
  title         = {First Global Extraction of Generalized Parton Distributions
                   from Experiment and Lattice Data with Next-to-Leading-Order Accuracy},
  journal       = {Phys. Rev. Lett.},
  volume        = {135},
  pages         = {261903},
  year          = {2025},
  doi           = {10.1103/qct5-y7rp},
  eprint        = {2509.08037},
  archivePrefix = {arXiv},
  primaryClass  = {hep-ph}
}

@article{Braun:2014BMMP,
  author        = {Braun, V. M. and Manashov, A. N. and M{\"u}ller, Dieter and
                   Pirnay, Bjoern M.},
  title         = {Deeply virtual {Compton} scattering to the twist-four accuracy:
                   Impact of finite-{$t$} and target mass corrections},
  journal       = {Phys. Rev. D},
  volume        = {89},
  pages         = {074022},
  year          = {2014},
  doi           = {10.1103/PhysRevD.89.074022},
  eprint        = {1401.7621},
  archivePrefix = {arXiv},
  primaryClass  = {hep-ph}
}

@misc{Chen:2026N3LODVCS,
  author        = {Chen, Long-Bin and Ji, Yao and Shi, Bo-Xuan},
  title         = {Towards Next-to-Next-to-Next-to-Leading Order {QCD} Predictions for Deeply Virtual {Compton} Scattering},
  year          = {2026},
  eprint        = {2612.29866},
  archivePrefix = {arXiv},
  primaryClass  = {hep-ph}
}

@article{Aliberti:2025WP25,
  author        = {Aliberti, R. and others},
  title         = {The anomalous magnetic moment of the muon in the Standard Model: an update},
  journal       = {Phys. Rep.},
  volume        = {1143},
  pages         = {1--158},
  year          = {2025},
  doi           = {10.1016/j.physrep.2025.08.002},
  eprint        = {2505.21476},
  archivePrefix = {arXiv},
  primaryClass  = {hep-ph}
}

@article{Baikov:2009bg,
  author        = {Baikov, P. A. and Chetyrkin, K. G. and Smirnov, A. V. and Smirnov, V. A. and Steinhauser, M.},
  title         = {Quark and Gluon Form Factors to Three Loops},
  journal       = {Phys. Rev. Lett.},
  volume        = {102},
  pages         = {212002},
  year          = {2009},
  doi           = {10.1103/PhysRevLett.102.212002},
  eprint        = {0902.3519},
  archivePrefix = {arXiv},
  primaryClass  = {hep-ph}
}

@article{Lee:2010cga,
  author        = {Lee, R. N. and Smirnov, A. V. and Smirnov, V. A.},
  title         = {Analytic Results for Massless Three-Loop Form Factors},
  journal       = {J. High Energy Phys.},
  volume        = {04},
  pages         = {020},
  year          = {2010},
  doi           = {10.1007/JHEP04(2010)020},
  eprint        = {1001.2887},
  archivePrefix = {arXiv},
  primaryClass  = {hep-ph}
}

@article{Braun:2020yib,
  author        = {Braun, V. M. and Manashov, A. N. and Moch, S. and Sch{\"o}nleber, J.},
  title         = {Two-loop coefficient function for {DVCS}: Vector contributions},
  journal       = {J. High Energy Phys.},
  volume        = {09},
  pages         = {117},
  year          = {2020},
  doi           = {10.1007/JHEP09(2020)117},
  note          = {\href{https://doi.org/10.1007/JHEP02(2022)115}{Erratum, J. High Energy Phys. \textbf{02} (2022) 115}},
  eprint        = {2007.06348},
  archivePrefix = {arXiv},
  primaryClass  = {hep-ph}
}

@article{Braun:2022bpn,
  author        = {Braun, V. M. and Ji, Y. and Sch{\"o}nleber, J.},
  title         = {Deeply Virtual {Compton} Scattering at Next-to-Next-to-Leading Order},
  journal       = {Phys. Rev. Lett.},
  volume        = {129},
  pages         = {172001},
  year          = {2022},
  doi           = {10.1103/PhysRevLett.129.172001},
  eprint        = {2207.06818},
  archivePrefix = {arXiv},
  primaryClass  = {hep-ph}
}

@article{Ji:2023xzk,
  author        = {Ji, Y. and Sch{\"o}nleber, J.},
  title         = {Two-loop coefficient functions in deeply virtual {Compton} scattering: flavor-singlet axial-vector and transversity case},
  journal       = {J. High Energy Phys.},
  volume        = {01},
  pages         = {053},
  year          = {2024},
  doi           = {10.1007/JHEP01(2024)053},
  eprint        = {2310.05724},
  archivePrefix = {arXiv},
  primaryClass  = {hep-ph}
}

@article{Ji:1997nk,
  author        = {Ji, Xiangdong and Osborne, Jonathan},
  title         = {One-loop {QCD} corrections to deeply-virtual {Compton} scattering: The parton helicity-independent case},
  journal       = {Phys. Rev. D},
  volume        = {57},
  pages         = {1337--1340},
  year          = {1998},
  doi           = {10.1103/PhysRevD.57.1337},
  eprint        = {hep-ph/9707254},
  archivePrefix = {arXiv}
}

@article{Ji:1998xh,
  author        = {Ji, Xiangdong and Osborne, Jonathan},
  title         = {One-loop corrections and all order factorization in deeply virtual {Compton} scattering},
  journal       = {Phys. Rev. D},
  volume        = {58},
  pages         = {094018},
  year          = {1998},
  doi           = {10.1103/PhysRevD.58.094018},
  eprint        = {hep-ph/9801260},
  archivePrefix = {arXiv}
}

@article{Belitsky:1997rh,
  author        = {Belitsky, A. V. and M{\"u}ller, D.},
  title         = {Predictions from conformal algebra for the deeply virtual {Compton} scattering},
  journal       = {Phys. Lett. B},
  volume        = {417},
  pages         = {129--140},
  year          = {1998},
  doi           = {10.1016/S0370-2693(97)01390-7},
  eprint        = {hep-ph/9709379},
  archivePrefix = {arXiv}
}

@article{Mankiewicz:1997bk,
  author        = {Mankiewicz, L. and Piller, G. and Stein, E. and V{\"a}nttinen, M. and Weigl, T.},
  title         = {{NLO} corrections to deeply-virtual {Compton} scattering},
  journal       = {Phys. Lett. B},
  volume        = {425},
  pages         = {186--192},
  year          = {1998},
  doi           = {10.1016/S0370-2693(98)00190-7},
  note          = {\href{https://doi.org/10.1016/S0370-2693(99)01053-9}{Erratum, Phys. Lett. B \textbf{461}, 423 (1999)}},
  eprint        = {hep-ph/9712251},
  archivePrefix = {arXiv}
}

@article{Mueller:1993hg,
  author  = {M{\"u}ller, D.},
  title   = {Conformal constraints and the evolution of the nonsinglet meson distribution amplitude},
  journal = {Phys. Rev. D},
  volume  = {49},
  pages   = {2525--2535},
  year    = {1994},
  doi     = {10.1103/PhysRevD.49.2525}
}

@article{Mueller:1994cn,
  author        = {M{\"u}ller, D.},
  title         = {Evolution of the pion distribution amplitude in next-to-leading order},
  journal       = {Phys. Rev. D},
  volume        = {51},
  pages         = {3855--3864},
  year          = {1995},
  doi           = {10.1103/PhysRevD.51.3855},
  eprint        = {hep-ph/9411338},
  archivePrefix = {arXiv}
}

@article{Remiddi:1999ew,
  author        = {Remiddi, E. and Vermaseren, J. A. M.},
  title         = {Harmonic polylogarithms},
  journal       = {Int. J. Mod. Phys. A},
  volume        = {15},
  pages         = {725--754},
  year          = {2000},
  doi           = {10.1142/S0217751X00000367},
  eprint        = {hep-ph/9905237},
  archivePrefix = {arXiv}
}

@misc{Goncharov:2001iea,
  author        = {Goncharov, A. B.},
  title         = {Multiple polylogarithms and mixed {Tate} motives},
  year          = {2001},
  eprint        = {math/0103059},
  archivePrefix = {arXiv}
}

@article{Belitsky:1999rd,
  author        = {Belitsky, A. V. and M{\"u}ller, D. and Niedermeier, L. and Sch{\"a}fer, A.},
  title         = {Deeply virtual {Compton} scattering in next-to-leading order},
  journal       = {Phys. Lett. B},
  volume        = {474},
  pages         = {163--169},
  year          = {2000},
  doi           = {10.1016/S0370-2693(99)01283-6},
  eprint        = {hep-ph/9908337},
  archivePrefix = {arXiv}
}

@article{Bijnens:1989ff,
  author  = {Bijnens, J. and Bramon, A. and Cornet, F.},
  title   = {Chiral perturbation theory for anomalous processes},
  journal = {Z. Phys. C},
  volume  = {46},
  pages   = {599--607},
  year    = {1990},
  doi     = {10.1007/BF01560261}
}

@article{Ametller:1991jv,
  author  = {Ametller, Ll. and Bijnens, J. and Bramon, A. and Cornet, F.},
  title   = {Transition form factors in {$\pi^0$}, {$\eta$}, and {$\eta'$} couplings to {$\gamma\gamma^*$}},
  journal = {Phys. Rev. D},
  volume  = {45},
  pages   = {986},
  year    = {1992},
  doi     = {10.1103/PhysRevD.45.986}
}

@article{Khodjamirian:1997tk,
  author        = {Khodjamirian, A.},
  title         = {Form factors of {$\gamma^*\rho\to\pi$} and {$\gamma^*\gamma\to\pi^0$} transitions and light-cone sum rules},
  journal       = {Eur. Phys. J. C},
  volume        = {6},
  pages         = {477--484},
  year          = {1999},
  doi           = {10.1007/s100520050357},
  eprint        = {hep-ph/9712451},
  archivePrefix = {arXiv}
}

@article{Musatov:1997pu,
  author        = {Musatov, I. V. and Radyushkin, A. V.},
  title         = {Transverse momentum and {Sudakov} effects in exclusive {QCD} processes: {$\gamma^*\gamma\to\pi^0$} form factor},
  journal       = {Phys. Rev. D},
  volume        = {56},
  pages         = {2713--2735},
  year          = {1997},
  doi           = {10.1103/PhysRevD.56.2713},
  eprint        = {hep-ph/9702443},
  archivePrefix = {arXiv}
}

@article{H1:2001nez,
  author        = {Adloff, C. and others},
  collaboration = {H1 Collaboration},
  title         = {Measurement of deeply virtual {Compton} scattering at {HERA}},
  journal       = {Phys. Lett. B},
  volume        = {517},
  pages         = {47--58},
  year          = {2001},
  doi           = {10.1016/S0370-2693(01)00939-X},
  eprint        = {hep-ex/0107005},
  archivePrefix = {arXiv}
}

@article{Collins:1998be,
  author        = {Collins, John C. and Freund, Andreas},
  title         = {Proof of factorization for deeply virtual {Compton} scattering in {QCD}},
  journal       = {Phys. Rev. D},
  volume        = {59},
  pages         = {074009},
  year          = {1999},
  doi           = {10.1103/PhysRevD.59.074009},
  eprint        = {hep-ph/9801262},
  archivePrefix = {arXiv}
}

@article{Lunghi:2002ju,
  author        = {Lunghi, E. and Pirjol, D. and Wyler, D.},
  title         = {Factorization in leptonic radiative {$B \to \gamma e \nu$} decays},
  journal       = {Nucl. Phys. B},
  volume        = {649},
  pages         = {349--364},
  year          = {2003},
  doi           = {10.1016/S0550-3213(02)01032-5},
  eprint        = {hep-ph/0210091},
  archivePrefix = {arXiv}
}

@article{Bosch:2003fc,
  author        = {Bosch, S. W. and Hill, R. J. and Lange, B. O. and Neubert, M.},
  title         = {Factorization and {Sudakov} resummation in leptonic radiative {$B$} decay},
  journal       = {Phys. Rev. D},
  volume        = {67},
  pages         = {094014},
  year          = {2003},
  doi           = {10.1103/PhysRevD.67.094014},
  eprint        = {hep-ph/0301123},
  archivePrefix = {arXiv}
}

\end{document}